\documentclass{article}

\usepackage[a4paper, hmargin=1in, top=1in, bottom=102.27pt, nohead, footskip=30pt]{geometry}

\usepackage{pgfplots}

\usepackage{amsmath, amssymb, amsthm, url}

\usepackage{mathtools}

\usepackage[affil-it]{authblk}

\usepackage{braket}

\usepackage{cite}

\usepackage[dvipsnames]{xcolor}

\usepackage{tikz}

\usepackage[colorlinks=true, linkcolor=blue, citecolor=blue, urlcolor=blue]{hyperref}
\hypersetup{pdftitle={Computational Complexity of Optimally Encoding a Qubit}, pdfauthor={Idris Delsol, Omar Fawzi, Akshay Ramachandran}, pdflang={en-GB}}

\definecolor{coral}{rgb}{1.0, 0.42, 0.42}
\definecolor{emeraldgreen}{HTML}{00875A}

\definecolor{oiblue}{HTML}{0072B2}
\definecolor{oivermillion}{HTML}{D55E00}
\definecolor{oigreen}{HTML}{009E73}
\definecolor{oiorange}{HTML}{E69F00}
\definecolor{oipurple}{HTML}{CC79A7}
\pgfplotsset{
    curve decoder/.style={color=oiblue, solid, thick, mark=none},
    curve berta/.style={color=oivermillion, densely dashdotted, thick, mark=none},
    curve decoupling/.style={color=oipurple, solid, thick, mark=triangle, mark size=1.8pt, mark repeat=2, mark options={solid}},
    curve single site/.style={color=black, dashed, thick, mark=none},
    curve polynomial/.style={color=oiorange, densely dotted, very thick, mark=none},
    curve lower bound/.style={color=oigreen, solid, thick, mark=o, mark size=1.6pt, mark repeat=2, mark options={solid}},
    accessible legend/.style={legend style={at={(0.5,-0.17)}, anchor=north, cells={anchor=west}, font=\small},
        legend image code/.code={\draw[mark repeat=2, mark phase=2] plot coordinates {(0cm,0cm) (0.4cm,0cm) (0.8cm,0cm) (1.2cm,0cm)};}},
}

\DeclareMathOperator{\Span}{Span}
\DeclareMathOperator{\rk}{rank}
\renewcommand{\vec}{\operatorname{vec}}
\DeclareMathOperator{\St}{St}
\DeclareMathOperator{\poly}{poly}

\newcommand{\NP}{\texttt{NP}}
\renewcommand{\P}{\texttt{P}}
\newcommand{\QMA}{\texttt{QMA}}

\newcommand{\A}{\mathcal{A}}
\newcommand{\cC}{\mathcal{C}}
\newcommand{\D}{\mathcal{D}}
\newcommand{\E}{\mathcal{E}}
\newcommand{\cH}{\mathcal{H}}
\newcommand{\cL}{\mathcal{L}}
\newcommand{\N}{\mathcal{N}}
\renewcommand{\S}{\mathcal{S}}
\newcommand{\V}{\mathcal{V}}

\newcommand{\C}{\mathbb{C}}
\newcommand{\Q}{\mathbb{Q}}
\newcommand{\R}{\mathbb{R}}
\newcommand{\Z}{\mathbb{Z}}

\newcommand{\tr}{\mathrm{tr}}
\newcommand{\Id}{\mathrm{Id}}

\newcommand{\ketbra}[2]{|#1\rangle\!\langle#2|}
\newcommand{\proj}[1]{|#1\rangle\!\langle#1|}

\newcommand{\Bell}{\proj{\Phi}}
\newcommand{\SWAP}{\mathrm{SWAP}}
\newcommand{\dist}{\mathrm{dist}}

\newtheorem{theorem}{Theorem}
\newtheorem{corollary}[theorem]{Corollary}
\newtheorem{lemma}[theorem]{Lemma}
\newtheorem{proposition}[theorem]{Proposition}

\theoremstyle{definition}
\newtheorem{definition}[theorem]{Definition}
\theoremstyle{remark}
\newtheorem{remark}[theorem]{Remark}

\pgfplotsset{compat=1.18}

\begin{document}

\title{Computational Complexity of Optimally Encoding a Qubit}

\author[1]{Idris Delsol}
\author[1]{Omar Fawzi}
\author[1,2]{Akshay Ramachandran}

\date{}

\affil[1]{Inria, ENS de Lyon, UCBL, LIP, Lyon, France}
\affil[2]{Computer Science Department, University of British Columbia, Canada}

\maketitle

\begin{abstract}
We consider the problem of optimally encoding a qubit for a given noise channel. We show that deciding if a quantum channel can perfectly preserve a qubit is \NP-hard. 
Equivalently, determining if the quantum independence number of a quantum graph is $\geq 2$ is \NP-hard.
In addition, we provide two hierarchies of semidefinite programs converging from above to the optimal entanglement fidelity, applicable to both isometric and general encoders.
\end{abstract}

\section{Introduction}

The reliable operation of quantum computers and communication networks depends on robust quantum error-correcting codes that have to be tailored to the specific noise models inherent to each hardware platform.
The optimal channel coding problem, that is, finding optimal quantum error-correcting codes given an arbitrary noise model, is therefore of paramount importance. 
This question has been extensively studied in the literature on quantum Shannon theory~\cite{Wilde.2013}. 
Here, we study this question from an algorithmic point of view following the works~\cite{Kosut.2009, Reimpell.2005, Yamamoto.2005, Berta.2019, Berta.2022, Webster.2025, Choukroun.2023}. 
The analogous classical problem (classical communication over a classical noisy channel) was studied in~\cite{Barman.2018} where the problem was shown to be \NP-hard and approximation algorithms were developed.
The problem of optimally encoding a classical bit into a pair of quantum states given an arbitrary quantum noise channel was also shown to be \NP-hard in~\cite{contraction_coef}.

In this work, we focus on the optimal encoding of a qubit.
Formally, given a noise channel $\N$, the optimal channel coding task for a qubit is to find an encoder and a decoder channel $\E$ and $\D$, such that $\D\N\E$ is as close as possible to the identity.
We assume that both the encoder's input and the decoder's output are single-qubit systems.
Furthermore, we consider the setting where the noise channel $\N$ is \emph{explicitly} specified by the list of its Kraus operators (see Definition~\ref{def:computational_model}). 
We use the entanglement fidelity, in the squared-fidelity convention, as a figure of merit for the error correction.
This quantity, introduced in~\cite{Schumacher.1996}, is defined as $F_e(\D\N\E) = \bra{\Phi}(\D\N\E \otimes \Id_R)(\Bell)\ket{\Phi}$ with $\ket{\Phi}$ a maximally entangled state between the input system of $\E$ and a single-qubit reference system $R$ which does not undergo noise.
For all $\D, \E$, $F_e(\D\N\E) \leq 1$ and, in the case of equality, $\D\N\E$ acts as the identity, so that $\N$ can be used to store or transmit at least one qubit of quantum information without error. 

Our first theorem states that it is \NP-hard to detect this case, which implies that the optimal channel coding problem is \NP-hard as well.

\begin{theorem}\label{thm:NP_completeness_MaxEntFidelity}
    There is a constant $0 < \kappa \leq 1$ such that it is \NP-hard to decide whether
    \begin{equation}\label{eq:NP_hardness_gap}
        \max_{\D,\E} F_e(\D\N\E) = 1, \text{ or } \max_{\D,\E} F_e(\D\N\E) \leq 1 - \frac{\kappa}{d_A^3},
    \end{equation}
    where the input system of $\N$ is $\cL(\C^{d_A})$ and $\N$ can be classically represented as in Definition~\ref{def:computational_model}.
    Moreover, the problem remains \NP-hard when restricted to channels of the form
    \begin{equation}\label{eq:form_restricted_channels}
    \N(x)=\sum_{a=1}^{r}\proj{a}\otimes R_axR_a^*,
    \end{equation}
    where $r\leq 2d_A^2$, the operators $R_a\in \cL(\C^{d_A})$ are invertible, and their coefficients are represented in the computational model of Definition~\ref{def:computational_model}.
\end{theorem}

We make a few remarks on this result.
First, by~\cite[Proposition~5.1]{Kretschmann.2004}, this theorem holds verbatim when the optimisation in eq.~\eqref{eq:NP_hardness_gap} is over isometric encoders, i.e., $\E : x \mapsto VxV^*$ with $V^*V = I_2$.
Second, this result can equivalently be interpreted as the \NP-hardness of deciding whether the \emph{quantum} independence number of a quantum graph is at least $2$ (see Section~\ref{sec:preliminaries} for definitions).
From this perspective, it provides a counterpart to the hardness results of~\cite{contraction_coef}, which concern the independence number of quantum graphs.
Interestingly, while deciding whether the independence number of a classical graph is at least $2$ is trivial, its two noncommutative generalisations considered here are distinct and give rise to two \NP-hard decision problems.
Third, our results complement recent developments in the computational complexity of quantum graphs and quantum channel capacities. Culf and Mehta~\cite{Culf.2023} investigate clique and independent set problems for quantum graphs implicitly specified by quantum circuits, establishing in particular the \QMA$(2)$-completeness of the clique problem.
Their notion of independent sets concerns the distinguishability of channel outputs rather than the preservation of quantum coherence within a code subspace.
More recently, Bhattacharyya, Mehta and Zhao~\cite{Bhattacharyya.2026} established the \QMA-hardness of estimating the quantum capacity of circuit-specified degradable channels, as well as the undecidability of a restricted variant of the entanglement-assisted one-shot zero-error classical capacity of explicitly specified classical-to-quantum channels.
In contrast, our results establish hardness within classical complexity theory for the unassisted transmission of a single qubit through a single use of a channel explicitly specified by its Kraus operators.
Fourth, the restriction of the optimal channel coding problem to channels of the form~\eqref{eq:form_restricted_channels} reveals a contrast between asymptotic and one-shot quantum communication. 
Indeed, deciding whether a single qubit can be transmitted perfectly through a single channel use remains \NP-hard even for channels whose quantum capacity satisfies $Q(\mathcal N)\geq\log_2 d_A-\log_2 3$, i.e., is within a constant additive gap of its maximal possible value (see Remark~\ref{rem:quantum_capacity}).

Under a suitable computational model, the above \NP-hardness result can be strengthened to a \NP-completeness result by a standard discretisation argument.
The inverse-polynomial promise gap in eq.~\eqref{eq:NP_hardness_gap} allows a polynomial-time verifier to certify YES instances using polynomial-size rational approximations of the encoding isometry and of a Stinespring isometry for the decoder.

\begin{proposition}\label{thm:NP_membership}
Given a channel $\N$ explicitly represented as in Definition~\ref{def:computational_model} and promised to satisfy eq.~\eqref{eq:NP_hardness_gap}, the problem of deciding which of the two conditions in eq.~\eqref{eq:NP_hardness_gap} $\N$ obeys is \NP-complete.
\end{proposition}

Turning to the algorithms for the problem, the bilinear structure of $\max_{\D,\E}F_e(\D\N\E)$ allows one to compute lower bounds via alternating semidefinite programming~\cite{Reimpell.2005}.
When restricting to isometric encoders, the optimisation over the decoder remains a semidefinite program, whereas the optimisation over the encoder becomes a non-convex optimisation problem over a Stiefel manifold.
Alternating optimisation nevertheless remains applicable by resorting to Riemannian optimisation over the encoder~\cite{Edelman.1998}.
Within this setting, we propose a second approach to computing lower bounds, based on the fact that the quality of quantum error correction can equivalently be assessed by how well the reference system is decoupled from the environment~\cite{Beny.2010}.
This approach replaces the optimisation over the decoder by a fidelity maximisation problem involving the complementary channel $\widehat{\N}$ of the noise channel $\N$.
Both formulations share the same algorithmic structure: for any fixed isometric encoder, the optimisation over the remaining variables is a semidefinite program, while Riemannian optimisation provides a practical approach to handling the non-convex optimisation over the encoder.

Beyond the computation of lower bounds via alternating optimisation, the common structure of these two formulations also allows us to derive two new converging semidefinite programming hierarchies of upper bounds on the optimal entanglement fidelity over isometric encoders.
Unlike the symmetric-extension-based hierarchies of~\cite{Berta.2019,Berta.2022}, our approach relies on polynomially parametrised dual solutions and matrix sum-of-squares certificates modulo the isometry constraints.
A closely related approach was recently developed by Ta and Tran~\cite{Ta.2026} for the transmission of classical information over quantum channels, using a product of spheres as the parameter space for the encoders. 
Here, we consider the transmission of quantum information, parametrise the encoders by a Stiefel manifold, and construct two distinct hierarchies based on decoder optimisation and environment decoupling, respectively.
Although these hierarchies are formulated for isometric encoders, they also yield converging upper bounds for general encoders by introducing a two-dimensional ancillary system in the encoder parametrisation.

The rest of this article is organised as follows: in Section~\ref{sec:preliminaries}, we recall basic notions in quantum information theory. 
In Section~\ref{sec:NP-completeness}, we construct the reduction underlying Theorem~\ref{thm:NP_completeness_MaxEntFidelity} and establish its correctness.
In Section~\ref{sec:bounds}, we introduce two optimisation formulations for isometric encoders and derive from them two semidefinite programming hierarchies of upper bounds converging to the optimal entanglement fidelity.
In Appendix~\ref{sec:computational_model}, we specify the computational model used in this article and establish that the reduction developed in Section~\ref{sec:NP-completeness} can be performed in polynomial time under this model.
The latter result, established in Section~\ref{sec:exact_construction}, completes the proof of Theorem~\ref{thm:NP_completeness_MaxEntFidelity}.
Finally, in Appendix~\ref{sec:NP_membership}, we prove membership in \NP~of the optimal channel coding problem under this computational model.

\section{Preliminaries}\label{sec:preliminaries}

We consider only finite-dimensional Hilbert spaces in this article. 
We use capital Roman letters to denote physical systems and for each system $X$, we write $\cH_X$ for its associated Hilbert space. 
We will unambiguously call the dimension of $\cH_X$ as a Hilbert space the ``dimension of the system $X$''. Given any system $S$, we write $S'$ for a copy of $S$.
For a compound system $AB$, we write $\cH_{AB} = \cH_A \otimes \cH_B$ for the corresponding Hilbert space and $I_{AB}$ for the identity operator on $\cH_{AB}$. 
The set of linear operators over $\cH$ is denoted $\cL(\cH)$ and is endowed with the Hilbert--Schmidt Hermitian product, which is defined for all $x, y \in \cL(\cH)$ by $\langle x| y \rangle = \tr(x^*y)$, where $x^*$ is the conjugate transpose of $x$. 
We use the notation $\langle x|y\rangle$ both for the Hilbert--Schmidt Hermitian product when $x,y \in \cL(\cH)$ and for the Hermitian product of $\cH$ when $x,y \in \cH$.
Also, when $x \in \cL(\cH)$, we write $\|x\|_2 = \sqrt{\langle x|x\rangle}$ for the Schatten 2-norm of $x$, and, when $x \in \cH$, $\|x\|_{\ell_2} = \sqrt{\langle x|x\rangle}$ for its $\ell_2$-norm.
When $x \in \cH$, $xx^* \in \cL(\cH)$ and we have the relation $\|xx^*\|_2 = \|x\|_{\ell_2}^2$.
Given $x \in \cL(\cH)$, we denote by $\|x\|_{\mathrm{op}}$ its operator norm, that is, the supremum of $\|xu\|_{\ell_2}$ over $u \in \cH$ unit vectors, i.e.\ $\|u\|_{\ell_2} = 1$.
Note that $\|x\|_{\mathrm{op}}$ coincides with the Schatten $\infty$-norm.
Also, for every $x \in \cL(\cH)$, we have $\|x\|_{\mathrm{op}} \leq \|x\|_2$.
Given $\S \subseteq \cL(\cH)$ a set of operators, we write its orthogonal complement $\S^{\perp}  =  \{x \in \cL(\cH) \mid \forall y \in \S, \langle x|y \rangle  =  0\}$.

The state of a quantum system is represented by a density operator $\rho \in \cL(\cH)$ which is positive semidefinite and of trace one. 
We write states with lowercase Greek letters and we write $\D(\cH)$ for the set of states over $\cH$. We use the fidelity as a measure of closeness between states.
Given $\rho, \sigma \in \D(\cH)$, the fidelity between them is defined as $F(\rho,\sigma) = \tr(\sqrt{\sqrt{\rho}\sigma\sqrt{\rho}})$. 
This quantity is symmetric and jointly concave in its arguments.

Physical transformations of quantum systems are represented by quantum channels, which are completely positive trace-preserving maps. 
Given such a channel $\N$ with input system $A$ and output system $B$, by Stinespring's dilation theorem~\cite{Stinespring.1955}, we can factorise $\N$ as $\N : x \mapsto \tr_{E_{\N}}(VxV^*)$ with $E_{\N}$ an auxiliary system called its \emph{environment} and $V : \cH_A \to \cH_B \otimes \cH_{E_{\N}}$ an isometry. 
The complementary channel of $\N$, written $\widehat{\N}$, is obtained by tracing out the output of $\N$ instead of its environment, that is $\widehat{\N} : x \mapsto \tr_B(VxV^*)$. 
Note that Stinespring dilations are unique up to partial isometries. 

When explicitly expanding the partial trace in the dilation of $\N$, we get its operator-sum decomposition $\N : x \mapsto \sum_{i=1}^k K_i x K_i^*$ with the $K_i$ operators satisfying $\sum_{i=1}^k K_i^*K_i = I_A$, with $I_A$ the identity operator in $\cL(\cH_A)$. 
The $(K_i)_{i \in [k]}$, where $[k] = \{1,\dots,k\}$, are called \emph{Kraus operators}~\cite{Kraus.1983}. 
The subspace of $\cL(\cH_A)$ 
\begin{equation}\label{eq:quantum_confusability_graph}
    G_\N = \Span \{ K_i^*K_j \mid i,j \in [k]\}
\end{equation}
is then the \emph{quantum confusability graph} of $\N$ and was introduced in~\cite{Duan.2009} as a generalisation of confusability graphs of classical channels, which are the workhorse of classical zero-error information theory~\cite{Shannon.1956}.
This structure allows us to algebraically express the decision problem in Theorem~\ref{thm:NP_completeness_MaxEntFidelity}. 
Indeed, by the Knill--Laflamme conditions~\cite{Knill.1997}, $\max_{\D,\E}F_e(\D\N\E) = 1$ if and only if there is an orthogonal projector $P$ of rank at least two such that $PG_\N P = \C P$.
Any non-zero orthogonal projector $P$ such that $PG_\N P = \C P$ is called a \emph{quantum anticlique}~\cite{Weaver.2010} and the maximum rank of quantum anticliques of $G_\N$ is called its \emph{quantum independence number}, denoted $\alpha_q(G_\N)$. 
Hence $\N$ is an accepting instance of the decision problem of Theorem~\ref{thm:NP_completeness_MaxEntFidelity} if and only if $\alpha_q(G_\N) \geq 2$.
Also, note that the zero-error one-shot capacity of $\N$, denoted $Q_0^{(1)}(\N)$, is closely related to the quantum independence number as $Q_0^{(1)}(\N)= \log_2(\alpha_q(G_\N))$~\cite{Duan.2013}.

\section{\NP-hardness}\label{sec:NP-completeness}

In this section, we reduce the \NP-complete problem Graph 2-CSP to the decision problem of Theorem~\ref{thm:NP_completeness_MaxEntFidelity}. The structure of our reduction is similar to the proof of Theorem~3 in~\cite{contraction_coef}.

We divide it into multiple lemmas for improved readability.
First, recall (see~\cite[Definition~3]{LeGall.2012}) that Graph 2-CSP is the problem of deciding if a constraint graph $G = (V,E)$ is satisfiable with respect to a set $\Sigma$ of `colours' and constraint maps $R_e : \Sigma \times \Sigma \to \{0,1\}$, $e \in E$, that is, to decide if it is possible to allocate a colour $\tau(v) \in \Sigma$ to each vertex $v \in V$ so that for all edges $(u,v) \in E$, $R_{(u,v)}(\tau(u), \tau(v)) = 1$. 
If for every colouring $\tau : V \to \Sigma$ the fraction of satisfied constraints is at most  $1-\eta$ then $G$ is $(1-\eta)$-unsatisfiable. 
Constraint graphs are undirected graphs by~\cite[Definition~3]{LeGall.2012}, so we take the convention that for $(u,v) \in E$ and $s,t \in \Sigma$, $R_{(u,v)}(s,t) = R_{(v,u)}(t,s)$.
We may assume that the constraint graph has no self-loops.\footnote{%
Replace each self-loop $e=(v,v)$ by an edge from $v$ to a new vertex $w_e$ with constraint $R'_{(v,w_e)}(s,t)=R_e(s,s)$.
This preserves the fraction of satisfied constraints for every colouring, independently of the colours of the new vertices.
For the instances of~\cite[Theorem~3]{LeGall.2012}, this replacement preserves bounded maximum degree and $\Theta(|V|)$ edges, so the soundness argument extends to the resulting graphs.}
As a corollary of~\cite[Theorem~3]{LeGall.2012}, there is a universal constant $\gamma > 0$ such that it is \NP-hard to decide, given a Graph 2-CSP instance $G$, constructed as in~\cite[Theorem~3]{LeGall.2012}\footnote{Theorem~3 in~\cite{LeGall.2012} provides a specific set of instances of Graph 2-CSP on which this problem is still \NP-complete, and which we use here as it is more convenient for our proofs.}, whether $G$ is satisfiable or $(1- \gamma)$-unsatisfiable.
In fact, it has even been shown in~\cite{Blier.2009, LeGall.2012} that this promise problem is in $\QMA_{\mathrm{log}}(2,1,1 - \Omega(1/\poly(n)))$, with $n = |\Sigma| \cdot |V|$.
Note that since the number of colours is constant for all graphs considered here (see~\cite[Theorem~3]{LeGall.2012}), $n$ is the number of vertices of $G$ up to a constant factor. 

A promise problem $(L, \bar{L})$, with $L, \bar{L}$ disjoint subsets of $\{0,1\}^*$, is in $\QMA_{\mathrm{log}}(2,a,b)$, introduced in~\cite{Blier.2009}, if there is a constant $c>0$ and a polynomial-time classical verification algorithm $\V$ that outputs the description of a quantum circuit $\V(x)$ acting on $O(\log n)$ qubits, satisfying the following property.
By writing $A_{\V(x)}$ for the \emph{acceptance effect} of the circuit $\V(x)$, so that applying $\V(x)$ is equivalent to measuring its input with the POVM $\{A_{\V(x)}, I - A_{\V(x)}\}$, we have for any $n$ and any instance $x$ of size $n$: 
\begin{enumerate}
    \item If $x \in L$, there are $u,v \in (\C^2)^{\otimes c \log n}$ unit vectors, called \emph{quantum proofs}, such that
    \begin{equation*}
        \tr(A_{\V(x)} uu^* \otimes vv^*) \geq a.
    \end{equation*}
    \item If $x \in \bar{L}$, for any unit vectors $u,v \in (\C^2)^{\otimes c \log n}$, 
    \begin{equation*}
        \tr(A_{\V(x)}uu^*\otimes vv^*) \leq b.
    \end{equation*}
\end{enumerate}

For the protocol of Le Gall, Nakagawa and Nishimura in~\cite[Theorem~5]{LeGall.2012} for the Graph 2-CSP problem we can even \emph{explicitly} and \emph{efficiently} express the coefficients of the acceptance effect $A_G$.
The alphabet $\Sigma$ has constant size $k$ and, given a graph $G = (V,E)$, we write $n = k|V|$, so that a quantum proof for the satisfiability of $G$ is in $\C^{|V|} \otimes \C^k = \C^n$. 
Note that $n$ is polynomial in the size of the binary description of $G$.

The protocol in~\cite[Theorem~5]{LeGall.2012} chooses one out of three tests to apply to the pair of candidate proofs $u,v$. 
Then $A_G$ is the mean of the acceptance \emph{projectors} of each of these tests: 
\begin{equation}\label{eq:decompo_A}
    A_G = \frac{1}{3}\left(P_{\mathrm{eq}} + P_{\mathrm{cons}} + Q \otimes Q\right).
\end{equation}
The projectors $P_{\mathrm{eq}}$, $P_{\mathrm{cons}}$ and $Q\otimes Q$ correspond to the equality, consistency and uniformity tests of the protocol in~\cite{LeGall.2012}.
We can easily express $P_{\mathrm{eq}}$ and $Q$ as  
\begin{equation}\label{eq:P_equality_Q}
    P_{\mathrm{eq}} =  \frac{I + \SWAP}{2},~Q = I_{|V|} \otimes \left(I_k - \frac{1}{k}J_k\right) + \frac{1}{n}J_{|V|} \otimes J_k,
\end{equation}
with $J_t$ the $t \times t$ matrix all of whose entries are equal to one and $\SWAP$ the swap unitary, that is, for $\ket{i},\ket{j} \in \C^n$, $\SWAP(\ket{i} \ket{j}) = \ket{j}\ket{i}$. 
Finally, $P_{\mathrm{cons}}$ is
\begin{equation}\label{eq:P_cons}
    P_{\mathrm{cons}} = \sum_{x \in V} \sum_{s \in \Sigma} \proj{xsxs}
    + \sum_{\substack{x,y \in V \\ x \neq y \\ (x,y) \in E}} \sum_{\substack{s,t \in \Sigma \\ R_{(x,y)}(s,t) = 1}} \proj{xsyt}
    + \sum_{\substack{x,y \in V \\ x \neq y \\ (x,y) \notin E}} \sum_{s,t \in \Sigma} \proj{xsyt}.
\end{equation}
The explicit derivation of these projectors from the protocol in~\cite{LeGall.2012} can be found in~\cite{contraction_coef}.
The coefficients of these projectors are then rationals with binary length $O(\log n)$, so that $A_G$ is computable exactly in time polynomial in $n$.

In the sequel, we write $\vec : \cL(\cH) \to \cH \otimes \cH$ for the isomorphism defined by $\vec(uv^*) = u \otimes \bar{v}$ for all $u,v \in \cH$, with $\bar{v}$ the complex conjugate of $v$. 
Furthermore, we let
\begin{equation}\label{eq:def_K_and_S}
    K = \ker(I - A_G) \subseteq \C^n \otimes \C^n, \quad \S = \vec^{-1}(K) \subseteq \cL(\C^n).
\end{equation}
A Gaussian elimination on the matrix $I - A_G$ yields a basis of $K$ with rational elements of binary length polynomial in $n$.
Then, we can construct a basis of $\S$ in time polynomial in $n$ by applying $\vec^{-1}$ to the basis elements of $K$, which amounts to a mere reordering of their coefficients (see similar derivations in~\cite[Appendix~A]{contraction_coef}).

For $x, y \in \cL(\C^n)$, we denote the distance, for the Schatten 2-norm, between $x$ and $y$ by $\dist(x,y) = \|x-y\|_2$. Then, for $x \in \cL(\C^n)$, let
\begin{equation}
    \dist(x,\S) = \inf_{s \in \S} \dist(x,s).
\end{equation}

\begin{lemma}[From $G$ to $\S$]\label{lemma:construction_S}
    Let $G$ be an instance of Graph 2-CSP, obtained as in~\cite[Theorem~3]{LeGall.2012}, promised to be either satisfiable or $(1-\gamma)$-unsatisfiable, with $\gamma$ the constant of~\cite[Theorem~3]{LeGall.2012}. 
    Let $n = |\Sigma| \cdot |V|$.
    Let $A_G$ be the acceptance effect of the protocol in~\cite{LeGall.2012} and let $\S$ be as defined in eq.~\eqref{eq:def_K_and_S}.
    Then, there is a constant $c_0 > 0$ such that
    \begin{enumerate}
        \item if $G$ is satisfiable then there is a rank-one projector in $\S$,
        \item if $G$ is $(1-\gamma)$-unsatisfiable, for all $x,y \in \C^n$, 
        \begin{equation}
            \dist(xy^*,\S)^2 \geq \frac{c_0}{n} \|x\|_{\ell_2}^2\|y\|_{\ell_2}^2.
        \end{equation}
    \end{enumerate}
\end{lemma}

\begin{proof}
    If $G$ is a satisfiable instance of Graph 2-CSP, let $\tau : V \to \Sigma$ be a colouring that satisfies the constraints.
    Let
    \begin{equation}\label{eq:witnessLGNN}
        \ket{w_\tau} = \frac{1}{\sqrt{|V|}} \sum_{u \in V} \ket{u}\ket{\tau(u)}.
    \end{equation}
    Then, we can check from eqs.~\eqref{eq:decompo_A}--\eqref{eq:P_cons} that $A_G \ket{w_\tau} \otimes \ket{w_\tau} = \ket{w_\tau} \otimes \ket{w_\tau}$.
    Then $(I - A_G)\ket{w_\tau} \otimes \ket{w_\tau} = 0$, so that 
    \begin{equation}
        \vec^{-1}(\ket{w_\tau} \otimes \ket{w_\tau}) = \proj{w_\tau} \in \S.
    \end{equation}
    Note that the witness we chose in eq.~\eqref{eq:witnessLGNN} is the one used in the completeness proof of the protocol of~\cite{LeGall.2012}.

    Since this protocol has a soundness of $1 - \Omega(1/n)$, as shown in~\cite{LeGall.2012}, there is a constant $c_0 > 0$ such that, if $G$ is $(1-\gamma)$-unsatisfiable, for all candidate quantum proofs, that is, unit vectors $x,y \in \C^n$, 
    \begin{equation}
        \tr(A_G xx^* \otimes yy^*) \leq 1 - \frac{c_0}{n}.
    \end{equation}
    Then
    \begin{equation}\label{eq:lower_bound_acceptance_effect_unit}
        \tr((I - A_G)xx^*\otimes yy^*) \geq \frac{c_0}{n}.
    \end{equation}
    By linearity of the trace, for general vectors $x,y \in \C^n$,
    \begin{equation}\label{eq:lower_bound_acceptance_effect}
        \tr((I - A_G)xx^*\otimes yy^*) \geq \frac{c_0}{n} \|xx^*\|_2\|yy^*\|_2 = \frac{c_0}{n} \|x\|_{\ell_2}^2 \|y\|_{\ell_2}^2.
    \end{equation}
    We can recast this trace inequality as a lower bound on the distance of $xy^*$ to $\S$.
    Indeed, $\vec$ is an isometry (see~\cite{Watrous.2018}) so that 
    \begin{equation}
        \dist(xy^*, \S) = \dist(\vec(xy^*), \vec(\S)) = \dist(x\otimes \bar{y}, K).
    \end{equation} 
     We denote by $P_K$ the orthogonal projector on $K$ and $P_{K^\perp} = I - P_K$ the orthogonal projector on $K^\perp$, which is the image space of $I-A_G$.
     Then, as $K$ is finite-dimensional, 
     \begin{equation}
         \dist(x \otimes \bar{y},K)^2 = \|x \otimes \bar y - P_Kx\otimes \bar y\|_{\ell_2}^2 = \|P_{K^\perp}x \otimes \bar y\|_{\ell_2}^2 = \tr(P_{K^\perp}xx^* \otimes \bar y  \bar{y}^*).
     \end{equation}
     Hence
     \begin{equation}\label{eq:dist_as_trace}
          \dist(xy^*, \S)^2 =  \tr(P_{K^\perp}xx^* \otimes \bar y \bar{y}^*).
     \end{equation}
     Finally, as $P_{K^\perp}$ is the orthogonal projector on the image space of $I - A_G$, we have $0 \leq I - A_G \leq P_{K^\perp}$, which yields the inequality
     \begin{equation}
          \dist(xy^*, \S)^2 =  \tr(P_{K^\perp}xx^* \otimes \bar{y} \bar{y}^*) \geq \tr((I - A_G) xx^* \otimes \bar y \bar{y}^*) \geq \frac{c_0}{n}\|x\|_{\ell_2}^2 \|y\|_{\ell_2}^2,
     \end{equation}
     where we replace $y$ by $\bar y$ in eq.~\eqref{eq:lower_bound_acceptance_effect}, which is possible as the latter inequality holds uniformly over all candidate quantum proofs.
\end{proof}

From $\S$, we construct a space $\widetilde{\S}$ such that $\widetilde{\S}^{\perp}$ is  self-adjoint and contains the identity.

\begin{lemma}[From $\S$ to $\widetilde{\S}$]\label{lemma:ortho_complement}
Let $\S \subseteq \cL(\cH)$ be a subspace and $\widetilde{\S} \coloneqq \begin{psmallmatrix}
    0 & 1 \\ 0 & 0
\end{psmallmatrix} \otimes \S + \begin{psmallmatrix}
    0 & 0 \\ 1  & 0
\end{psmallmatrix} \otimes \S^* + \begin{psmallmatrix}
    1 & 0 \\ 0 & -1
\end{psmallmatrix} \otimes (\S + \S^*)$, where $\S^* = \{s^* \mid s \in \S\}$, i.e.
\begin{equation}\label{eq:gadget}
\widetilde{\S} \coloneqq \left\{\begin{pmatrix} a + b^* & c \\ d^*& -(a+b^*)\end{pmatrix} \; \middle| \; a,b,c,d \in \S\right\}.
\end{equation}
Then, $I \in \widetilde{\S}^\perp$ and for all $s \in \widetilde{\S}^\perp$, $s^* \in \widetilde{\S}^\perp$,  since
\begin{equation}\label{eq:ortho_complement}
\widetilde{\S}^\perp = \left\{\begin{pmatrix}x & w\\z^* & y\end{pmatrix} \; \middle| \; w,z \in \S^\perp, x-y \in \S^\perp \cap \S^{*\perp} \right\}.
\end{equation}
\end{lemma}

\begin{proof}
    For $w,x,y,z \in \cL(\cH)$ and $a,b,c,d \in \S$ we have
\begin{equation}\label{eq:hermitian_product_general_term}
\left\langle \begin{pmatrix} a + b^* & c \\ d^* & -(a+b^*)\end{pmatrix} \Bigg| \begin{pmatrix} x & w \\ z^* & y\end{pmatrix} \right\rangle = \langle a+b^*| x - y \rangle + \langle d^*| z^* \rangle + \langle c|w\rangle.
\end{equation}
Thus, if $w,z \in \S^\perp$ and $x-y \in \S^\perp \cap \S^{*\perp}$, 
\begin{equation}
\begin{pmatrix}
    x & w \\ z^* & y
\end{pmatrix} \in \widetilde{\S}^\perp.
\end{equation}

Conversely, if the left-hand side of eq.~\eqref{eq:hermitian_product_general_term} is zero for all $a,b,c,d \in \S$, then we can simplify its right-hand side by taking only one of the operators $a,b,c,d$ to be non-zero, which yields $x-y \in \S^\perp \cap \S^{*\perp}$, $z, w \in \S^\perp$, by studying the four cases.
\end{proof}

This lemma allows us to express $\widetilde{\S}^\perp$ as the confusability graph of a channel $\N$, i.e.\ $G_\N = \widetilde{\S}^\perp$.

\begin{lemma}[From $\widetilde{\S}^\perp$ to $G_\N$, see~{\cite[Lemma~2]{Duan.2009}}]\label{lemma:S_to_confusability_graph} For $\S \subseteq \cL(\cH)$ a subspace, there is a channel $\N$ such that $\S = G_\N$ if and only if $\S$ is self-adjoint and contains the identity.
\end{lemma}

Actually, so as to ensure that our reduction can be computed in polynomial time, we construct a specific set of channels, which can be constructed efficiently from a basis of $\S$, whose quantum graphs coincide with $\widetilde{\S}^\perp$ and which all satisfy the promise of eq.~\eqref{eq:NP_hardness_gap}.

\begin{definition}\label{def:instances_reduction}
    Let $G$ be an instance of Graph 2-CSP as in~\cite[Theorem~3]{LeGall.2012}, and $\widetilde{\S}$ constructed from $G$ as in Lemma~\ref{lemma:ortho_complement}. 
    Let $H_1, \dots, H_m$ be Hermitian operators that form an orthonormal basis of $\widetilde{\S}^\perp$. 
    We denote
    \begin{equation}
        F_{j,+} = \frac{1}{2m}\left(I_{2n} + \frac{H_j}{2} \right), \quad F_{j,-} = \frac{1}{2m}\left(I_{2n} - \frac{H_j}{2} \right).
    \end{equation}
    For each $a \in [m] \times \{+,-\}$, let $R_a \in \C^{2n \times 2n}$ be such that $R_a^*R_a = F_a$ and let
    \begin{equation}
        K_a = \ket{a} \otimes R_a.
    \end{equation}
    We consider the channels $\N_G : \cL(\C^{2n}) \to \cL(\C^{2m} \otimes \C^{2n})$, where, for $x \in \cL(\C^{2n})$,
    \begin{equation}\label{eq:def_channels_reduction}
        \N_G(x) = \sum_{a\in[m]\times\{+,-\}} K_a x K_a^* = \sum_{a \in [m] \times \{+,-\}} \proj{a} \otimes R_axR_a^*.
    \end{equation}
\end{definition}

We will justify in Section~\ref{sec:exact_construction} that, given an instance $G$ of Graph 2-CSP, it is possible to compute exactly the Kraus operators $R_a$ in polynomial time.
Suffice it to say now that these operators $R_a$ are well-defined since the $F_a$ are positive for all $a$.
Furthermore, $\sum_{a}K_a^*K_a = \sum_{a}R_a^*R_a = \sum_{j=1}^m F_{j,+} + \sum_{j=1}^m F_{j,-} = I_{2n}$.
Hence, the maps $\N_G$ defined in eq.~\eqref{eq:def_channels_reduction} are indeed channels.

\begin{lemma}\label{lemma:confus_graph_instances}
    Let $\N_G$ and $\widetilde{\S}$ be as in Definition~\ref{def:instances_reduction}. Then the quantum confusability graph of $\N_G$ is 
    \begin{equation}
        G_{\N_G} = \widetilde{\S}^{\perp}.
    \end{equation}
\end{lemma}

\begin{proof}
The quantum confusability graph of $\N_G$ is spanned by the products $K_a^*K_b = \delta_{a,b}R_a^*R_b$.
Therefore, all terms with $a \neq b$ vanish and $G_{\N_G}$ is spanned by the operators $R_a^*R_a = F_a$. 
By Lemma~\ref{lemma:ortho_complement}, $I_{2n} \in \widetilde{\S}^\perp$, so that, for all $a$, $F_a \in \widetilde{\S}^{\perp}$, hence $G_{\N_G} \subseteq \widetilde{\S}^{\perp}$.
Conversely, $F_{j,+} - F_{j,-} = \frac{1}{2m}H_j$, so that the space spanned by the $(H_j)_{j \in [m]}$, namely $\widetilde{\S}^{\perp}$, is a subspace of $G_{\N_G}$. Therefore $G_{\N_G} = \widetilde{\S}^\perp$.
\end{proof}

To transfer the gap between satisfiable and $(1-\gamma)$-unsatisfiable instances $G$ to the decision problem on channels of Theorem~\ref{thm:NP_completeness_MaxEntFidelity}, we relate the quantum independence number $\alpha_q(\widetilde{\S}^{\perp}) = \alpha_q(G_{\N_G})$ to the minimal distance of rank-one operators to $\S$, which is itself related to the satisfiability of $G$.

\begin{lemma}\label{lemma:S_to_independence_number}
    Let $\S \subseteq \cL(\cH)$ be a subspace, let $\widetilde{\S}$ be defined as in Lemma~\ref{lemma:ortho_complement}, and let $\delta \in (0,1]$.
    \begin{enumerate}
        \item if there is a rank-one projector $uu^* \in \S$, then $\alpha_q(\widetilde{\S}^\perp) \geq 2$,
        \item if, for all $x,y \in \cH$, $\dist(xy^*,\S)^2 \geq \delta\|x\|_{\ell_2}^2\|y\|_{\ell_2}^2$, then for all $w,z \in \cH\oplus \cH$,
        \begin{equation}
            \dist(wz^*,\widetilde{\S})^2 \geq \frac{\delta}{2}\|w\|_{\ell_2}^2\|z\|_{\ell_2}^2.
        \end{equation}
    \end{enumerate}
    In particular, the second point implies that if $\alpha_q(\widetilde{\S}^{\perp}) \geq 2$, then there are unit vectors $x,y \in \cH$ such that $xy^* \in \S$.
\end{lemma}

\begin{proof}
For the first point, let $uu^* \in \S$ be a rank-one projector and $\tilde{u} = (u,0)^T$, $\tilde{v} = (0, u)^T$. 
Then 
\begin{equation}
P = \tilde{u}\tilde{u}^* + \tilde{v}\tilde{v}^* = 
\begin{pmatrix} uu^* & 0 \\ 0 & uu^* \end{pmatrix}
\end{equation}
is a rank-two orthogonal projector such that $P\widetilde{\S}^\perp P = \C P$. 
Indeed, consider a general element $s \in \widetilde{\S}^{\perp}$ conjugated by $P$:
\begin{equation}\label{eq:conjugation_by_projector}
PsP = P\begin{pmatrix}x & w \\ z^* & y \end{pmatrix}P 
= \begin{pmatrix}
\langle uu^*| x\rangle uu^* & \langle uu^*| w\rangle uu^* \\
\langle uu^*|z^* \rangle uu^* & \langle uu^*|y\rangle uu^*
\end{pmatrix}.
\end{equation}
By Lemma~\ref{lemma:ortho_complement}, $w, z \in \S^\perp$, so that the off-diagonal terms in the right-hand side of eq.~\eqref{eq:conjugation_by_projector} vanish. 
Furthermore, by the same lemma,  $x-y \in \S^\perp$, hence $\langle uu^*| x \rangle = \langle uu^*| y \rangle \eqqcolon \lambda$.
Thus, $PsP = \lambda P$.

For the proof of the second point, let $w,z \in \cH\oplus \cH$ with $w = (a,b)^T$ and $z = (c,d)^T$.
Suppose $w,z$ are unit vectors, that is $\|w\|_{\ell_2} = \|z\|_{\ell_2} = 1$.
By the parallelogram identity, for all $h \in \cL(\cH)$,
\begin{equation}
    \|ac^* - h\|_2^2 + \|bd^* + h\|_2^2 \geq \frac{1}{2}\|ac^* + bd^*\|_2^2.
\end{equation}
Then, let 
\begin{equation}
   s = \begin{pmatrix}
        h & x \\
        y^* & -h
    \end{pmatrix} \in \widetilde{\S},
\end{equation}
with $x,y \in \S$ and $h=p+q^*$, $p,q \in \S$.
We have
\begin{align}
     \|wz^* - s\|_2^2
    &= \|ac^* - h\|_2^2 + \|bd^* + h\|_2^2 + \|ad^* - x\|_2^2 + \|bc^* - y^*\|_2^2 \\
    &\geq \frac{1}{2}\|ac^* + bd^*\|_2^2 +\|ad^* - x\|_2^2 + \|bc^* - y^*\|_2^2 \\
    &\geq \frac{1}{2}\|ac^* + bd^*\|_2^2 + \delta r, \text{ with }  r = \|a\|_{\ell_2}^2 \|d\|_{\ell_2}^2 + \|b\|_{\ell_2}^2 \|c\|_{\ell_2}^2, 
\end{align}
where we used the parallelogram identity for the first inequality, and, in the last inequality, the assumption that for all vectors $u,v \in \cH$, $\dist(uv^*,\S)^2 \geq \delta \|u\|_{\ell_2}^2\|v\|_{\ell_2}^2$, applied to $ad^*$ and, since $\|bc^* - y^*\|_2 = \|cb^* - y\|_2$ with $y \in \S$, to $cb^*$.
Then, we can take the infimum over $s \in \widetilde{\S}$ to get
\begin{equation}
    \dist(wz^*,\widetilde{\S})^2 = \inf_{s \in \widetilde{\S}} \|wz^* - s\|_2^2 \geq \frac{1}{2}\|ac^* + bd^*\|_2^2 + \delta r.
\end{equation}
Let $\alpha = \|a\|_{\ell_2}^2$, $\beta = \|c\|_{\ell_2}^2$. 
Since we took $w,z$ of unit norm, $r=\alpha(1-\beta) + (1-\alpha)\beta$ and
\begin{align}
    \|ac^* + bd^*\|_2^2 &\geq (\|ac^*\|_2 - \|bd^*\|_2)^2 \\
    &= \left(\sqrt{\alpha \beta} - \sqrt{(1-\alpha)(1-\beta)} \right)^2 \\
    &= 1 - r - 2\sqrt{\alpha \beta (1-\alpha)(1-\beta)}\\
    &\geq 1-2r,
\end{align}
where we used the triangle inequality in the first inequality and the inequality of arithmetic and geometric means for the last.
Hence, $\|ac^* + bd^*\|_2^2 + 2r \geq 1$.
Since $\delta \leq 1$, we finally have
\begin{equation}\label{eq:distance_unit_vectors}
    \dist(wz^*,\widetilde{\S})^2 \geq \frac{\delta}{2}(\|ac^* + bd^*\|_2^2 + 2r) \geq \frac{\delta}{2}. 
\end{equation}
Then, for general vectors $w,z \in \cH \oplus \cH$,
\begin{equation}\label{eq:distance_general_vectors}
    \dist(wz^*,\widetilde{\S})^2 \geq \frac{\delta}{2}\|w\|_{\ell_2}^2 \|z\|_{\ell_2}^2.
\end{equation}
Indeed, this inequality is trivial if at least one of these vectors is null.
In the case where $\|w\|_{\ell_2} \|z\|_{\ell_2} > 0$, we can normalise $w$ and $z$, and eq.~\eqref{eq:distance_unit_vectors} then yields eq.~\eqref{eq:distance_general_vectors}.

In particular, if the quantum independence number of $\widetilde{\S}^{\perp}$ is at least $2$, there is an orthogonal projector $P$ of rank at least $2$ such that $P\widetilde{\S}^{\perp}P = \C P$.
We can write $P = \sum_{i=1}^t u_iu_i^*$ with  $t\geq 2$ and $(u_i)_{i \in [t]}$ an orthonormal basis of the range of $P$.
Then, for $y \in \widetilde{\S}^\perp$, there is $\lambda \in \C$ such that
\begin{equation}
    \lambda P = PyP = \sum_{i,j} (u_i^*yu_j) u_iu_j^*. 
\end{equation}
For $i \neq j$, $u_i^*yu_j = \lambda u_i^*Pu_j = \lambda u_i^*u_j=0$, so that the cross-terms $u_i^*yu_j$ vanish for all $y \in \widetilde{\S}^{\perp}$.
Therefore, for $i \neq j$, $u_ju_i^* \in (\widetilde{\S}^\perp)^\perp = \widetilde{\S}$.
By the contrapositive of the second point, for every $\delta \in (0,1]$, there are unit vectors $x,y$ such that $\dist(xy^*,\S)^2 < \delta$. 
Hence, by compactness of the unit sphere of $\cH$ and continuity of $(x,y)\mapsto\dist(xy^*,\S)$, there are $x,y \in \cH$ unit vectors with $\dist(xy^*,\S) = 0$, i.e.\ $xy^* \in \S$.
\end{proof}

Before proving Theorem~\ref{thm:NP_completeness_MaxEntFidelity}, it only remains to prove that the channels of Definition~\ref{def:instances_reduction} satisfy the promise of eq.~\eqref{eq:NP_hardness_gap}.

 \begin{proposition}\label{prop:fidelity_instances}
     Let $\N_G$ be as in Definition~\ref{def:instances_reduction}.
     Let $V: \C^{2} \to \C^{2n}$ be an isometry and, for $a \in [m]\times\{+,-\}$, let $A_a = V^*F_aV$, using the notation of Definition~\ref{def:instances_reduction}, and let $\E_V : x \mapsto VxV^*$.
     Then
     \begin{equation}\label{eq:fidelity_instances}
         \max_\D F_e(\D\N_G\E_V) = \frac{1}{4}\sum_a \left(\tr \sqrt{A_a} \right)^2 = \frac{1}{2} + \frac{1}{2} \sum_a \sqrt{\det A_a}.
     \end{equation}
 \end{proposition}

\begin{proof}
For $a \in [m] \times \{+,-\}$, let $B_a = R_aV$, and choose a decoder $\D$ with Kraus operators $(D_l)_l$.
Then, see~\cite{Nielsen.2010},
\begin{equation}\label{eq:fidelity_kraus}
    F_e(\D\N_G\E_V) = \frac{1}{4} \sum_{l,a} |\tr(D_l\ket{a} \otimes B_a)|^2.
\end{equation}
Let us write the singular value decomposition of $B_a = s_{1,a} \ketbra{x_{1,a}}{z_{1,a}} + s_{2,a}\ketbra{x_{2,a}}{z_{2,a}}$, with $\ket{x_{i,a}}, \ket{z_{i,a}}$, $i \in \{1,2\}$, unit vectors. 
Then, we denote $\ket{\tilde{x}_{i,a}} = \ket{a} \otimes \ket{x_{i,a}}$, which are also unit vectors.
Therefore,
\begin{equation}
    \sum_l |\tr(D_l\ket{a}\otimes B_a)|^2 = \sum_l \Bigl| \sum_{i=1}^2s_{i,a}\bra{z_{i,a}}D_l \ket{\tilde{x}_{i,a}}\Bigr|^2 = \|s_{1,a} \xi_{1,a} + s_{2,a}\xi_{2,a}\|_{\ell_2}^2,    
\end{equation}
where we denote by $\xi_{i,a}$ the vector  $\left(\bra{z_{i,a}}D_l\ket{\tilde{x}_{i,a}}\right)_l$.
By the triangle inequality,
\begin{equation}\label{eq:fidelity_upper_bound_kraus}
     \sum_l |\tr(D_l\ket{a}\otimes B_a)|^2 \leq \left(s_{1,a} \|\xi_{1,a}\|_{\ell_2} + s_{2,a}\|\xi_{2,a}\|_{\ell_2}\right)^2.
\end{equation}
We now have to upper bound the $\ell_2$-norm of $\xi_{i,a}$:
\begin{equation}
     \|\xi_{i,a}\|_{\ell_2}^2 = \sum_{l}|\bra{z_{i,a}}D_l\ket{\tilde{x}_{i,a}}|^2.
\end{equation}
By the Cauchy--Schwarz inequality, and since $\braket{z_{i,a}|z_{i,a}} = 1$, for all $i,a$,
\begin{equation}
    |\bra{z_{i,a}}D_l\ket{\tilde{x}_{i,a}}|^2 \leq \bra{\tilde{x}_{i,a}}D_l^*D_l\ket{\tilde{x}_{i,a}}.
\end{equation}
Thus,
\begin{equation}
     \|\xi_{i,a}\|_{\ell_2}^2 \leq \sum_{l}\bra{\tilde{x}_{i,a}}D_l^*D_l\ket{\tilde{x}_{i,a}} = 1,
\end{equation}
where we used that since $\D$ is a channel, $\sum_{l}D_l^*D_l = I_{2m}\otimes I_{2n}$.
Combining this upper bound with equations~\eqref{eq:fidelity_kraus} and~\eqref{eq:fidelity_upper_bound_kraus} yields
\begin{equation}\label{eq:upper_bound_arbitrary_deco}
F_e(\D\N_G\E_V) = \frac{1}{4}  \sum_{l,a} |\tr(D_l\ket{a}\otimes B_a)|^2  \leq \frac{1}{4} \sum_{a}(s_{1,a} + s_{2,a})^2 = \frac{1}{4}\sum_{a}\left(\tr\left(\sqrt{A_a}\right)\right)^2,
\end{equation}
since $A_a = V^*R_a^*R_aV = B_a^*B_a$.
The right-hand side of this inequality does not depend on the chosen decoder, thus
\begin{equation}
    \max_{\D}F_e(\D\N_G\E_V) \leq \frac{1}{4}\sum_{a}\left(\tr\left(\sqrt{A_a}\right)\right)^2.
\end{equation}

We now construct a decoder that achieves equality in eq.~\eqref{eq:upper_bound_arbitrary_deco}.
Let $J_a : \C^{2n} \to \C^{2m} \otimes \C^{2n}$ be the injection isometry defined by $J_a \ket{x} = \ket{a} \otimes \ket{x}$ for all $\ket{x} \in \C^{2n}$.
Given $a$, the polar decomposition of $B_a$ is $B_a = U_a |B_a|$ with $|B_a| = \sqrt{B_a^*B_a} = \sqrt{A_a}$. 
Then, $U_a : \C^2 \to \C^{2n}$ is a partial isometry on the support of $B_a^*B_a = A_a$.
Since $A_a = V^*F_aV$ and the operator $F_a$ is positive definite (indeed $F_a \geq I_{2n}/(4m)$, as $\|H_j\|_{\mathrm{op}} \leq \|H_j\|_2 = 1$), $A_a$ is positive definite as well and its support is $\C^2$.
Hence, $U_a$ is an isometry, that is $U_a^*U_a = I_2$. 
Now, we let $\Pi = \sum_a J_aU_aU_a^*J_a^*$.
It is an orthogonal projector, since the ranges of the isometries $J_aU_a$ are pairwise orthogonal.
Let $(f_k)_k$ be an orthonormal basis of the range of $I-\Pi$, and let $\D$ be the decoder with Kraus operators $D_a = U_a^*J_a^*$, for $a\in[m]\times\{+,-\}$, and $D_{0,k} = \ket{0}\bra{f_k}$, for all $k$, that is
\begin{equation}
    \D(x) = \sum_{a} U_a^*J_a^*xJ_aU_a + \tr\bigl((I-\Pi)x\bigr)\proj{0}.
\end{equation}
Since $\sum_a D_a^*D_a + \sum_k D_{0,k}^*D_{0,k} = \Pi + (I-\Pi) = I$, $\D$ is a channel.
As $(I-\Pi)J_bB_b = 0$ for all $b$, the operators $D_{0,k}$ do not contribute to $F_e(\D\N_G\E_V)$ in eq.~\eqref{eq:fidelity_kraus}.
Then,
\begin{equation}\label{eq:explicit_fidelity}
    F_e(\D\N_G\E_V) = \frac{1}{4} \sum_{a,b} |\tr(D_a\ket{b}\otimes B_b)|^2 = \frac{1}{4}\sum_a |\tr(U_a^*U_a\sqrt{A_a})|^2 = \frac{1}{4}\sum_a \left(\tr\left(\sqrt{A_a}\right)\right)^2,
\end{equation}
where we used that for $a,b \in [m] \times \{+,-\}$, $U_a^*J_a^*\ket{b}\otimes U_b = U_a^*J_a^*J_bU_b = \delta_{a,b}I_2$, so that the terms with $a \neq b$ in eq.~\eqref{eq:explicit_fidelity} vanish.
Hence, we have shown the left-most equality in eq.~\eqref{eq:fidelity_instances},
\begin{equation}
    \max_{\D} F_e(\D\N_G\E_V) = \frac{1}{4}\sum_a \left(\tr\left(\sqrt{A_a}\right)\right)^2.
\end{equation}
Now, since $A_a \in \C^{2 \times 2}$, denoting by $\lambda_1,\lambda_2>0$ the eigenvalues of $A_a$, we have
\begin{equation}
    \left(\tr(\sqrt{A_a}) \right)^2 = \left(\sqrt{\lambda_1} + \sqrt{\lambda_2}\right)^2 = \lambda_1 + \lambda_2 + 2\sqrt{\lambda_1\lambda_2}  = \tr(A_a) + 2 \sqrt{\det(A_a)}.
\end{equation}
Since $\sum_{a} A_a = \sum_a V^*F_aV = I_2$, we have
\begin{equation}
    \frac{1}{4}\sum_a \left(\tr(\sqrt{A_a}) \right)^2 = \frac{1}{2} + \frac{1}{2} \sum_a \sqrt{\det(A_a)}.
\end{equation}
\end{proof}

We can now prove that the channels $\N_G$ of Definition~\ref{def:instances_reduction} are valid instances of the promise problem of Theorem~\ref{thm:NP_completeness_MaxEntFidelity}, that is that they obey eq.~\eqref{eq:NP_hardness_gap}.

\begin{proposition}\label{prop:valid_instance}
    There is a rational constant $0 < \kappa \leq 1$ such that, for $\N_G$ as in Definition~\ref{def:instances_reduction} with $G$ as in~\cite[Theorem~3]{LeGall.2012}, in particular $G$ a Graph 2-CSP instance promised to be either satisfiable or $(1-\gamma)$-unsatisfiable, we have 
    \begin{enumerate}
        \item If $G$ is satisfiable, $\max_{\D,\E}F_e(\D\N_G\E) = 1$.
        \item If $G$ is $(1-\gamma)$-unsatisfiable, $\max_{\D,\E}F_e(\D\N_G\E) \leq 1 - \kappa/d_A^3$, where $d_A$ is the input dimension of $\N_G$.
    \end{enumerate}
    In both items, the equality or inequality holds regardless of whether the maximisation is over general or isometric encoders.
    In particular, $\N_G$ is a valid instance of the promise problem of Theorem~\ref{thm:NP_completeness_MaxEntFidelity}.
    
\end{proposition}
\begin{proof}
     First, suppose that $G$ is satisfiable. Then, by Lemma~\ref{lemma:construction_S}, there is a rank-one projector in $\S$.
     By Lemma~\ref{lemma:S_to_independence_number}, this implies that the quantum independence number of $\widetilde{\S}^{\perp}$ is at least $2$.
     By Lemma~\ref{lemma:confus_graph_instances}, $\widetilde{\S}^\perp$ is the confusability graph of $\N_G$, which is the space spanned by the products $(K_a^*K_b)_{a,b}$.
     Thus, there is a projector of rank at least $2$, denoted $P$, such that, for all $a,b$, there is $\lambda_{ab}\in\C$ with 
     \begin{equation}
         P K_a^*K_b P = \lambda_{ab} P.
     \end{equation}
     Hence $\N_G$ satisfies the Knill--Laflamme conditions~\cite{Knill.1997} and there are an isometric encoder $\E_V$ and a decoder $\D$ such that 
     \begin{equation}
         F_e(\D\N_G\E_V) = 1.
     \end{equation}
     Therefore $\max_{\D,\E} F_e(\D\N_G\E) = 1$ regardless of whether the maximisation is over general or isometric encoders.

     Now, suppose that $G$ is $(1-\gamma)$-unsatisfiable, and fix an isometry $V : \C^2 \to \C^{2n}$.
    By Proposition~\ref{prop:fidelity_instances}, for the isometric encoder $\E_V : x \mapsto VxV^*$,
    \begin{equation}
        \max_{\D} F_e(\D\N_G\E_V) = \frac{1}{2} + \frac{1}{2}\sum_a \sqrt{\det(A_a)},
    \end{equation}
    where $A_a = V^*F_aV$ and the maximum is over decoding channels.
    In particular,
    \begin{equation}
        A_{j,+}  = \frac{1}{2m}\left(I_2 + \frac{V^*H_jV}{2}\right), \;  A_{j,-}  = \frac{1}{2m}\left(I_2 - \frac{V^*H_jV}{2}\right).
    \end{equation}
    Let
    \begin{equation}
        B_j = V^*H_jV = t_j I_2 + \boldsymbol b_j \cdot \boldsymbol \sigma, \qquad t_j \in \R,\quad \boldsymbol b_j \in \R^3,
    \end{equation}
where $\boldsymbol \sigma = (\sigma_x,\sigma_y,\sigma_z)$ is the vector of Pauli matrices (see~\cite{Nielsen.2010}), and set
\begin{equation}
    x_{j,+} = 1 + \frac{t_j}{2},
    \qquad
    x_{j,-} = 1 - \frac{t_j}{2}.
\end{equation}
Then
\begin{equation}
    A_{j,+} = \frac{1}{2m} \left(x_{j,+} I_2 + \frac{\boldsymbol b_j \cdot \boldsymbol \sigma}{2}\right), \; A_{j,-} = \frac{1}{2m} \left(x_{j,-} I_2 - \frac{\boldsymbol b_j \cdot \boldsymbol \sigma}{2}\right).
\end{equation}
The eigenvalues of $\boldsymbol b_j \cdot \boldsymbol \sigma$ are $\|\boldsymbol b_j\|_{\ell_2}$ and $-\|\boldsymbol b_j\|_{\ell_2}$.
Indeed, the anticommutation relations
\begin{equation}
    \sigma_k\sigma_\ell+\sigma_\ell\sigma_k
    = 2\delta_{k\ell}I_2
\end{equation}
imply
\begin{equation}
    (\boldsymbol b_j \cdot \boldsymbol \sigma)^2
    = \|\boldsymbol b_j\|_{\ell_2}^2 I_2.
\end{equation}
Thus every eigenvalue $\lambda$ satisfies $\lambda^2 = \|\boldsymbol b_j\|_{\ell_2}^2$.
Moreover, their sum vanishes because the Pauli matrices are traceless, which proves the claim.

Consequently, for either $s \in \{+,-\}$, the eigenvalues of
$A_{j,s}$ are, up to their order,
\begin{equation}
    \frac{1}{2m}
    \left(x_{j,s}+\frac{\|\boldsymbol b_j\|_{\ell_2}}{2}\right),
    \qquad
    \frac{1}{2m}
    \left(x_{j,s}-\frac{\|\boldsymbol b_j\|_{\ell_2}}{2}\right).
\end{equation}
Since $F_{j,s}>0$ and $V$ is an isometry, $A_{j,s}>0$.
In particular, both factors below are positive, and
\begin{equation}
    \sqrt{\det(A_{j,s})}
    = \frac{1}{2m}
    \sqrt{
    \left(x_{j,s}-\frac{\|\boldsymbol b_j\|_{\ell_2}}{2}\right)
    \left(x_{j,s}+\frac{\|\boldsymbol b_j\|_{\ell_2}}{2}\right)
    }.
\end{equation}
Applying the Cauchy--Schwarz inequality to the sum over $s \in \{+,-\}$, and using $x_{j,+}+x_{j,-}=2$, gives
\begin{align}
    \sum_{s\in\{+,-\}}\sqrt{\det(A_{j,s})}
    &\leq \frac{1}{2m}
    \sqrt{
    \left(\sum_{s\in\{+,-\}}
    \left(x_{j,s}-\frac{\|\boldsymbol b_j\|_{\ell_2}}{2}\right)\right)
    \left(\sum_{s\in\{+,-\}}
    \left(x_{j,s}+\frac{\|\boldsymbol b_j\|_{\ell_2}}{2}\right)\right)
    }
    \\
    &= \frac{1}{2m}
    \sqrt{(2-\|\boldsymbol b_j\|_{\ell_2})
          (2+\|\boldsymbol b_j\|_{\ell_2})}
    \\
    &= \frac{1}{m}
    \sqrt{1-\frac{\|\boldsymbol b_j\|_{\ell_2}^2}{4}}.
\end{align}
Summing over $j$ and applying Cauchy--Schwarz once more, we obtain
\begin{align}
    \max_{\D} F_e(\D\N_G\E_V)
    &\leq \frac{1}{2}
    + \frac{1}{2m}\sum_{j=1}^m
    \sqrt{1-\frac{\|\boldsymbol b_j\|_{\ell_2}^2}{4}} \\
    &\leq \frac{1}{2} + \frac{1}{2}\sqrt{1-\frac{1}{4m}\sum_{j=1}^m\|\boldsymbol b_j\|_{\ell_2}^2}.\label{eq:upper_bound_fidelity_proof}
\end{align}

We now bound the sum $\sum_{j\in[m]}\|\boldsymbol b_j\|_{\ell_2}^2$ from below.
Let $u = V\ket{0}$ and $v = V\ket{1}$ with $\{\ket{0},\ket{1}\}$ the computational basis, that is the eigenbasis of $\sigma_z$.
Then, for every $j$, 
\begin{align}
    |u^*H_jv|^2 &= |\bra{0}B_j\ket{1}|^2 \\
    &= |t_j\braket{0|1} + b_{j,x}\bra{0}\sigma_x\ket{1} + b_{j,y}\bra{0}\sigma_y\ket{1} + b_{j,z}\bra{0}\sigma_z\ket{1}|^2 \\
    &= |b_{j,x} -ib_{j,y}|^2 \\
    &= b_{j,x}^2 + b_{j,y}^2 \\
    &\leq \|\boldsymbol b_j\|_{\ell_2}^2.
\end{align}

Recall that, when $G$ is $(1-\gamma)$-unsatisfiable, the distance bound proved in Lemma~\ref{lemma:construction_S}, combined with the second point of Lemma~\ref{lemma:S_to_independence_number}, gives
\begin{equation}
    \dist(uv^*,\widetilde{\S})^2 \geq \frac{\delta}{2},
    \qquad
    \delta=\frac{c_0}{n},
\end{equation}
for all unit vectors $u,v\in\C^{2n}$, where the distance is taken in the Hilbert--Schmidt norm.
Here $\delta\leq1$, as required in Lemma~\ref{lemma:S_to_independence_number}, since Lemma~\ref{lemma:construction_S} gives $\delta \leq \dist(xy^*,\S)^2 \leq \|xy^*\|_2^2 = 1$ for unit vectors $x,y\in\C^n$.
As the $H_j$ form a Hermitian Hilbert--Schmidt orthonormal basis of $\widetilde{\S}^{\perp}$, we have
\begin{equation}
    \sum_{j=1}^m |u^*H_jv|^2
    = \|P_{\widetilde{\S}^{\perp}}(uv^*)\|_2^2
    = \|uv^* - P_{\widetilde{\S}}(uv^*)\|_{2}^2
    = \dist(uv^*,\widetilde{\S})^2
    \geq \frac{\delta}{2},
\end{equation}
where $P_{\widetilde{\S}}, P_{\widetilde{\S}^{\perp}}$ are the orthogonal projectors on $\widetilde{\S}$ and $\widetilde{\S}^\perp$ respectively.
They are super-operators mapping $\cL(\C^{2n})$ into itself.

Therefore, 
\begin{equation}
    \sum_{j=1}^m \|\boldsymbol b_j\|_{\ell_2}^2 \geq \sum_{j=1}^m |u^*H_jv|^2 =  \dist(uv^*,\widetilde{\S})^2
    \geq \frac{\delta}{2}.
\end{equation}

Combining this inequality with eq.~\eqref{eq:fidelity_instances} and eq.~\eqref{eq:upper_bound_fidelity_proof}, we get
\begin{equation}
    \max_{\D}F_e(\D\N_G\E_V)
    \leq \frac{1}{2}
    +\frac{1}{2}\sqrt{1-\frac{\delta}{8m}}
    \leq 1-\frac{\delta}{32m},
\end{equation}
where the last inequality follows from $\sqrt{1-y}\leq 1-y/2$ for $0\leq y\leq1$.
This bound holds for every isometry $V$.
Using $m\leq4n^2$ and $\delta=c_0/n$, we conclude that
\begin{equation}\label{eq:max_difelity_instance}
    \max_{\D,\E_V}F_e(\D\N_G\E_V)
    \leq 1-\frac{\delta}{32m}
    \leq 1-\frac{c_0}{128n^3},
\end{equation}
where the maximisation is over all isometric encoders, and where we recall that the input space of $\N_G$ has dimension $2n$, so that eq.~\eqref{eq:max_difelity_instance} gives the same exponent for the gap as eq.~\eqref{eq:NP_hardness_gap}.

Finally, by~\cite[Proposition~5.1]{Kretschmann.2004}, for every CPTP encoder $\E$ and decoder $\D$, there exists an isometric encoder $\E_V$ such that
\begin{equation}
    F_e(\D\N_G\E_V) \geq F_e(\D\N_G\E)^2.
\end{equation}
Consequently, the optimum over arbitrary CPTP encoders satisfies
\begin{equation}
    F_e^*(\N_G)
    \leq \sqrt{F_{e,\mathrm{iso}}^*(\N_G)}
    \leq \sqrt{1-\frac{c_0}{128n^3}}
    \leq 1-\frac{c_0}{256n^3},
\end{equation}
where $F_e^*(\N_G) = \max_{\D,\E}F_e(\D\N_G\E)$ with the maximisation over all CPTP encoders, and $F_{e,\mathrm{iso}}^*(\N_G) = \max_{\D,\E_V}F_e(\D\N_G\E_V)$, where the maximisation is over isometric encoders only. 
Hence, when $G$ is $(1-\gamma)$-unsatisfiable, $\N_G$ is a valid instance of the promise problem of Theorem~\ref{thm:NP_completeness_MaxEntFidelity} regardless of whether the maximisation in eq.~\eqref{eq:NP_hardness_gap} is done over isometric or general CPTP encoders, where any rational $\kappa \in (0,\min\{1, c_0/32\}]$ works, since $d_A = 2n$ gives $c_0/(256n^3) = (c_0/32)/d_A^3$.
\end{proof}

Finally, we can aggregate all these lemmas to prove Theorem~\ref{thm:NP_completeness_MaxEntFidelity}.

\begin{proof}[Proof of Theorem~\ref{thm:NP_completeness_MaxEntFidelity}]

    To prove the hardness, let $\N_G$ be as in Definition~\ref{def:instances_reduction}. 
    We have already shown in Proposition~\ref{prop:valid_instance} that $\N_G$ is then a valid instance of the promise problem in Theorem~\ref{thm:NP_completeness_MaxEntFidelity}.

    If $\max_{\D,\E}F_e(\D\N_G\E) = 1$, regardless of whether the maximisation is over general or isometric encoders, then, by the Knill--Laflamme conditions~\cite{Knill.1997}, the quantum independence number of the quantum confusability graph of $\N_G$ is at least $2$.
    By Lemma~\ref{lemma:confus_graph_instances}, $G_{\N_G} = \widetilde{\S}^{\perp}$, so that $\alpha_q(\widetilde{\S}^{\perp}) \geq 2$.
    Then, by Lemma~\ref{lemma:S_to_independence_number}, there is a rank-one element $xy^* \in \S$ with $x,y$ unit vectors.
    Finally, by Lemma~\ref{lemma:construction_S}, if $G$ were $(1-\gamma)$-unsatisfiable, for all unit vectors $x,y \in \C^n$, we would have $\dist(xy^*,\S)^2\geq \frac{c_0}{n}$ with $c_0 > 0$.
    Since $\dist(xy^*,\S) = 0$, this is not possible, hence $G$ is satisfiable.

    Now, suppose that $\max_{\D,\E}F_e(\D\N_G\E) \leq 1 - \frac{\kappa}{d_A^3}$. 
    Then, by the first item in Proposition~\ref{prop:valid_instance}, if $G$ were satisfiable, we would have $\max_{\D,\E}F_e(\D\N_G\E) = 1$.
    Therefore, $G$ is $(1-\gamma)$-unsatisfiable, adhering to the promise for unsatisfiable instances.
\end{proof}

This establishes the correctness of the reduction and the claimed inverse-polynomial promise gap. It remains to show that the Kraus operators of the constructed channels can be computed in polynomial time in the computational model of Definition~\ref{def:computational_model}. This is established in Appendix~\ref{sec:exact_construction}, thereby completing the proof of Theorem~\ref{thm:NP_completeness_MaxEntFidelity}.

\begin{remark}\label{rem:quantum_capacity}
The channels arising in our reduction have quantum capacity within a constant additive gap of its maximal possible value.
Indeed, channels of the form~\eqref{eq:form_restricted_channels} are degradable since their complementary channel, given by
\begin{equation*}
    \widehat{\N}(x)
    =\sum_a\tr(R_a^*R_a x)\proj{a},
\end{equation*}
is obtained by tracing out the quantum output register of $\N$.
Their quantum capacity is therefore given by
\begin{equation*}
    Q(\N)=\max_\rho\sum_a p_a S(\rho_a),
\end{equation*}
where $p_a=\tr(R_a\rho R_a^*)$ and $\rho_a=R_a\rho R_a^*/p_a$ for $p_a>0$ (see~\cite{Devetak.2005}).
By construction (see Definition~\ref{def:instances_reduction}), the operators $R_a$ satisfy
\begin{equation*}
    \frac{1}{4m}I_{d_A}
    \leq R_a^*R_a
    \leq \frac{3}{4m}I_{d_A}.
\end{equation*}
For the maximally mixed input, this implies that $\|\rho_a\|_{\mathrm{op}}\leq 3/d_A$ and hence that
\begin{equation*}
    S(\rho_a)
    \geq -\log_2\|\rho_a\|_{\mathrm{op}}
    \geq \log_2 d_A-\log_2 3.
\end{equation*}
Consequently, $Q(\mathcal N)\geq\log_2 d_A-\log_2 3$ for all channels arising in our reduction.
\end{remark}

\section{Bounds on the optimal entanglement fidelity}\label{sec:bounds}

By Theorem~\ref{thm:NP_completeness_MaxEntFidelity}, it is \NP-hard to distinguish channels with optimal entanglement fidelity $1$ from channels with optimal entanglement fidelity at most $1-\Omega(1/d_A^3)$. 
This rules out, unless $\P = \NP$, a polynomial-time algorithm approximating the optimal fidelity to arbitrary precision on all channels. 
This motivates the development of numerical methods for computing lower and upper bounds on the optimal fidelity, with the aim of achieving a favourable trade-off between the tightness of the bounds and their computational cost. 
We work with the optimal entanglement fidelity over isometric encoders
\begin{equation}
    F_{e,\mathrm{iso}}^*(\N) = \max_{\D,\E_V}F_e(\D\N\E_V),
\end{equation}
where $\E_V : x \mapsto VxV^*$, with $V^*V=I_2$. 
The optimal fidelity $F_e^*(\N) = \max_{\D,\E}F_e(\D\N\E)$ over general encoders satisfies $F_{e,\mathrm{iso}}^*(\N)\leq F_e^*(\N)\leq\sqrt{F_{e,\mathrm{iso}}^*(\N)}$ by~\cite[Proposition~5.1]{Kretschmann.2004}.
Hence, if $L\leq F_{e,\mathrm{iso}}^*(\N)\leq U$, then
\begin{equation}\label{eq:bounds_general_encoders}
    L\leq F_e^*(\N)\leq \min\{1,\sqrt{U}\}.
\end{equation}

Moreover, the optimisation over general encoders can be reduced to an optimisation over isometric encoders on an enlarged system. Indeed, for any fixed decoder, the entanglement fidelity is linear in the encoder, so that an optimal encoder can be chosen among the extreme points of the convex set of encoding channels. By Choi's characterisation of extreme quantum channels~\cite{Choi.1975}, such an encoder has Kraus rank at most two and hence admits a Stinespring representation with a two-dimensional environment $\cH_C$. Consequently,
\begin{equation}
    F_e^*(\N)=F_{e,\mathrm{iso}}^*(\N\circ\tr_C).
\end{equation}

Thus, the methods developed below for isometric encoders also apply to general encoders, at the expense of doubling the input dimension of the noise channel. In our numerical illustrations, we restrict ourselves to isometric encoders.
We first write $F_{e,\mathrm{iso}}^*(\N)$ as a maximum over isometric encoders of values of semidefinite programs (Section~\ref{sec:stiefel_sdps}), and we dualise these programs (Section~\ref{sec:duality_fixed_encoder}). Lower bounds follow from optimisation of the encoder (Section~\ref{sec:stiefel_sdps}), and upper bounds from dual solutions that depend polynomially on the encoder (Section~\ref{sec:upper_bounds}).
Throughout this section, $\N$ is a channel with input system $A$, output system $B$ and environment $E$, of respective dimensions $d_A$, $d_B$ and $d_E$, and $R$ is a two-dimensional reference system.
$\widehat{\N}$ is the complementary channel of $\N$ with input space $A$, output $E$ and environment $B$.

\subsection{Two semidefinite programs at fixed encoder}\label{sec:stiefel_sdps}

Given an isometric encoder $\E_V : x \mapsto VxV^*$ with $V^*V=I_2$, we write
\begin{equation}
    \rho_{AR}(V) = \E_V \otimes \Id_R(\proj{\Phi}) = (V\otimes I_R)\Bell(V\otimes I_R)^* = \frac{1}{2}\sum_{i,j=0}^1 V\ketbra{i}{j}V^*\otimes\ketbra{i}{j},
\end{equation}
the state obtained by encoding one half of the maximally entangled state $\proj{\Phi}$.
The set of isometries from $\C^2$ to $\C^{d_A} = \cH_A$, i.e.\ of the isometric encoders of a qubit, is then the \emph{Stiefel manifold} $\St(d_A,2) = \{V \in \C^{d_A\times 2} \mid V^*V = I_2\}$.
It is a compact real algebraic manifold, see~\cite{Edelman.1998, Absil.2008} for its geometry and~\cite{Russkikh.2025} for its use in quantum information.

\paragraph{Optimisation over the decoders for a fixed encoder.}
For a decoder $\D : \cL(\cH_B) \to \cL(\cH_{R'})$, whose output system is $R'$, a copy of $R$, let
\begin{equation}
    H_\D = \sum_{i,j=0}^1\D^*(\ketbra{i}{j})\otimes\ketbra{i}{j} \in \cL(\cH_B\otimes\cH_{R})
\end{equation}
be the unnormalised Choi operator associated with its adjoint $\D^*$.
Note that $\D^*$ is the map that satisfies for all $x \in \cL(\cH_{R'})$ and $y \in \cL(\cH_B)$, $\langle x|\D(y)\rangle = \langle \D^*(x)|y \rangle$; in particular, $\tr(x^*\D(y)) = \tr(\D^*(x^*)y)$.
By the Choi--Jamio{\l}kowski isomorphism applied to the completely positive and unital map $\D^*$, $\D\mapsto H_\D$ is a bijection between decoders and operators $H\geq0$ such that $\tr_R(H) = I_B$~\cite{Watrous.2018}. Since $\Bell = \frac{1}{2}\sum_{i,j}\ketbra{i}{j}\otimes\ketbra{i}{j}$,
\begin{equation}
     (\D^*\otimes\Id_R)(\Bell) = \frac{1}{2}H_\D.
\end{equation}
Then
\begin{align}
    F_e(\D\N\E_V) &= \bra{\Phi} (\D\N\E_V \otimes \Id_R)(\proj{\Phi})\ket{\Phi} \\
    &= \tr(\proj{\Phi} (\D \otimes \Id_R)(\N \otimes \Id_R)(\rho_{AR}(V))) \\
    &= \tr(2(\D^*\otimes \Id_R)(\proj{\Phi})B(V)) \\
    &= \tr(H_\D B(V)),
\end{align}
with
\begin{equation}
    B(V) = \frac{1}{2}(\N\otimes\Id_R)(\rho_{AR}(V)).
\end{equation}
Therefore, $F_{e,\mathrm{iso}}^*(\N) = \max_{V\in\St(d_A,2)}\gamma_{\mathrm{dec}}(V)$, where
\begin{equation}\label{eq:primal_decoder}
    \gamma_{\mathrm{dec}}(V) = \max\left\{\tr(H B(V)) \;\middle|\; H \in \cL(\cH_{BR}),\ H \geq 0,\ \tr_R(H) = I_B\right\} = \max_{\D}F_e(\D\N\E_V).
\end{equation}
For a fixed encoder, this SDP optimises the same decoder objective as the decoder step of the alternating method of~\cite{Reimpell.2005}. 
This step is implemented in~\cite{Reimpell.2005} by an iteration on Kraus operators of the decoders, rather than by solving the SDP in the Choi representation used here.

\paragraph{Decoupling formulation.}
Let $\tau_{ER}(V) = (\widehat{\N}\otimes\Id_R)(\rho_{AR}(V))$ be the joint state of the environment of $\N$ and of the reference system. The following theorem replaces the optimisation over decoders by a measure of the correlations between the environment and the reference system.

\begin{theorem}[Decoupling formulation, see~\cite{Beny.2010}]\label{thm:channel_to_complementary}
    For every channel $\N$ and every isometric encoder $\E_V$,
    \begin{equation}\label{eq:channel_to_complementary}
        \max_{\D} F_e(\D\N\E_V) = \max_{\sigma \in \D(\cH_E)} \left[F\left(\tau_{ER}(V), \sigma \otimes \tfrac{I}{2}\right)\right]^2.
    \end{equation}
\end{theorem}

\begin{proof}
    This is the fixed-state recovery duality stated at the end of~\cite{Beny.2010}, specialised to the input state $I_2/2$ and the target channel $\Id_{R'}$.
    We include a proof for completeness.
    Let $N : \cH_A \to \cH_B\otimes\cH_E$ be a Stinespring isometry of $\N$, and let $\ket{\psi} = (NV\otimes I_R)\ket{\Phi}$, so that $\psi_{ER} = \tau_{ER}(V)$ and $\psi_{BR} = (\N\otimes\Id_R)(\rho_{AR}(V))$.
    A decoder $\D : \cL(\cH_B)\to\cL(\cH_{R'})$ has a Stinespring isometry $W : \cH_B \to \cH_{R'}\otimes\cH_G$, where $G$ is an auxiliary system.
    Let $\ket{\omega} = (W\otimes I_{ER})\ket{\psi}$, and let $\ket{\Phi}$ also denote the maximally entangled state of $\cH_{R'}\otimes\cH_R$.
    Since $\omega$ is a pure state,
    \begin{equation}
        F_e(\D\N\E_V) = \bra{\Phi}\tr_{GE}(\proj{\omega})\ket{\Phi} = \max_{\zeta}\,|\langle\Phi\otimes\zeta|\omega\rangle|^2,
    \end{equation}
    where the maximum is over the unit vectors $\ket{\zeta}\in\cH_G\otimes\cH_E$ (up to a reordering of the tensor factors).
    This is the special case of Uhlmann's theorem~\cite{Uhlmann.1976} where one of the two states, here $\proj{\Phi}$, is pure.
    
    \emph{Upper bound.}
    Let $\ket{\zeta}$ attain this maximum and let $\sigma = \tr_G\proj{\zeta}$, a state on $E$.
    Then $\tr_{R'G}\proj{\Phi\otimes\zeta} = \sigma\otimes\tfrac{I}{2}$, and $\tr_{R'G}\proj{\omega} = \tau_{ER}(V)$, since $W$ acts on $B$ only.
    Since the fidelity does not decrease under partial traces, $|\langle\Phi\otimes\zeta|\omega\rangle| \leq F(\tau_{ER}(V),\sigma\otimes\tfrac{I}{2})$.

    \emph{Lower bound.}
    Let $\sigma$ be a state on $E$, let $G$ be a system with $\dim\cH_G\geq\max\{d_E, d_B/2\}$, and let $\ket{\zeta}\in\cH_G\otimes\cH_E$ be a purification of $\sigma$, which exists since $\dim\cH_G\geq d_E$.
    The vectors $\ket{\psi}$ and $\ket{\Phi}\otimes\ket{\zeta}$ are purifications of $\tau_{ER}(V)$ and $\sigma\otimes\tfrac{I}{2}$, with purifying systems $B$ and $R'G$ respectively.
    Let $T = \tr_{ER}(\ketbra{\psi}{\Phi\otimes\zeta})$, an operator from $\cH_{R'}\otimes\cH_G$ to $\cH_B$, so that $\langle\Phi\otimes\zeta|(W\otimes I_{ER})|\psi\rangle = \tr(WT)$ for every operator $W:\cH_B\to\cH_{R'}\otimes\cH_G$.
    By Uhlmann's theorem~\cite{Uhlmann.1976}, $\tr|T| = F(\tau_{ER}(V),\sigma\otimes\tfrac{I}{2})$.
    If $T = U|T|$ is a polar decomposition, then $U^*$ is a partial isometry whose initial space is the range of $T$, and $\tr(U^*T) = \tr|T|$.
    Since $\dim(\cH_{R'}\otimes\cH_G) = 2\dim\cH_G\geq d_B$, $U^*$ extends to an isometry $W:\cH_B\to\cH_{R'}\otimes\cH_G$ that coincides with $U^*$ on the range of $T$, so that $|\langle\Phi\otimes\zeta|(W\otimes I_{ER})|\psi\rangle| = \tr|T| = F(\tau_{ER}(V),\sigma\otimes\tfrac{I}{2})$.
    The decoder $x\mapsto\tr_G(WxW^*)$ then satisfies $F_e(\D\N\E_V)\geq F(\tau_{ER}(V),\sigma\otimes\tfrac{I}{2})^2$.
   
    Maximising over decoders in the first case and over $\sigma$ in the second gives eq.~\eqref{eq:channel_to_complementary}.
\end{proof}

In particular, the left-hand side is $1$ if and only if $\tau_{ER}(V) = \sigma\otimes\frac{I}{2}$ for some state $\sigma$, i.e.\ if and only if the environment is decoupled from the reference system. This is the decoupling form of the Knill--Laflamme conditions~\cite{Knill.1997, Dupuis.2010}.
Combining Theorem~\ref{thm:channel_to_complementary} with the semidefinite program for the fidelity in~\cite[Section~3.2.2]{Watrous.2018}, we obtain a semidefinite program with a rank constraint.

\begin{corollary}\label{coro:SDP_rank}
    For every channel $\N$, $\sqrt{F_{e,\mathrm{iso}}^*(\N)}$ is the value of the following rank-constrained semidefinite program:
    \begin{align}
        \textbf{Maximise:}& \quad \frac{1}{2}\tr(X + X^*) \\
        \textbf{Subject to:}& \quad
        \begin{pmatrix} (\widehat{\N}\otimes \Id_R)(\rho) & X \\ X^* & \sigma \otimes \tfrac{I}{2} \end{pmatrix}
        \geq 0, \\
        & \quad X \in \cL(\cH_{ER}),\ \sigma \in \D(\cH_{E}),\ \rho \in \D(\cH_{AR}), \\
        & \quad \tr_{A}(\rho) = \tfrac{I}{2},\ \rk(\rho) = 1.
    \end{align}
\end{corollary}

\begin{proof}
    For fixed $\rho$ and $\sigma$, the maximum over $X$ is $F((\widehat{\N}\otimes \Id_R)(\rho), \sigma\otimes\frac{I}{2})$~\cite[Section~3.2.2]{Watrous.2018}. It remains to see that the rank-one states $\rho$ with $\tr_A(\rho) = \frac{I}{2}$ are exactly the states $\rho_{AR}(V)$. If $\rho = \proj{\psi}$ has such a partial trace, the Schmidt decomposition~\cite[Section~2.5]{Nielsen.2010} gives 
    \begin{equation}
    \ket{\psi} = \frac{1}{\sqrt{2}}\sum_{i=0}^1\ket{a_i}\otimes U\ket{i},
    \end{equation}
    with $(\ket{a_0},\ket{a_1})$ orthonormal and $U$ unitary.
    Since $(I\otimes U)\ket{\Phi} = (U^T\otimes I)\ket{\Phi}$, we have $\ket{\psi} = (V\otimes I_R)\ket{\Phi}$ with the isometry $V = \sum_i\ketbra{a_i}{i}U^T$.
    The converse is clear.
\end{proof}

Rank-constrained semidefinite programs have been studied, e.g., in~\cite{Briet.2014}, while semidefinite relaxations of optimisation problems over Stiefel manifolds have been considered, e.g., in~\cite{Gilman.2025}.
By parametrising the rank-one states in terms of isometric encoders, we reformulate both problems as optimisation problems over a Stiefel manifold:
\begin{equation}\label{eq:two_stiefel_sdps}
    F_{e,\mathrm{iso}}^*(\N) = \max_{V\in\St(d_A,2)}\gamma_{\mathrm{dec}}(V), \qquad \sqrt{F_{e,\mathrm{iso}}^*(\N)} = \max_{V\in\St(d_A,2)}\gamma_{\mathrm{comp}}(V),
\end{equation}
where
\begin{equation}\label{eq:primal_complementary}
    \gamma_{\mathrm{comp}}(V) = \max_{\sigma \in \D(\cH_E)}F\left(\tau_{ER}(V), \sigma\otimes\tfrac{I}{2}\right).
\end{equation}
Note that, by Theorem~\ref{thm:channel_to_complementary}, $\gamma_{\mathrm{comp}}(V)$ and $\gamma_{\mathrm{dec}}(V)$ are related by
\begin{equation}\label{eq:relation_gammas}
\gamma_{\mathrm{comp}}(V) = \sqrt{\gamma_{\mathrm{dec}}(V)}.
\end{equation}
The maxima in eq.~\eqref{eq:two_stiefel_sdps} are attained since $\St(d_A,2)$ is compact and $\gamma_{\mathrm{dec}}$, $\gamma_{\mathrm{comp}}$ are continuous. 
While $\gamma_{\mathrm{dec}}(V)$ and $\gamma_{\mathrm{comp}}(V)$ can be computed by semidefinite programming for any fixed isometry $V$, the outer maximisation over $\St(d_A,2)$ is non-convex and is computationally hard, as established in Theorem~\ref{thm:NP_completeness_MaxEntFidelity}.

Nonetheless, any isometry $V$ together with a feasible decoder $H$, or a feasible state $\sigma$, gives a lower bound:
\begin{equation}
    \tr(HB(V)) \leq \gamma_{\mathrm{dec}}(V) \leq F_{e,\mathrm{iso}}^*(\N), \qquad F\left(\tau_{ER}(V),\sigma\otimes\tfrac{I}{2}\right)^2 \leq \gamma_{\mathrm{comp}}(V)^2 \leq F_{e,\mathrm{iso}}^*(\N).
\end{equation}

Good encoders are searched for by local optimisation over the Stiefel manifold, for instance by alternating between an optimal decoder (resp.\ state) and an encoder update as in~\cite{Reimpell.2005}. 
The methods we implemented for the decoupling formulation of Corollary~\ref{coro:SDP_rank} and for the decoder formulation of eq.~\eqref{eq:primal_decoder} are described in Section~\ref{sec:numerics}.

\subsection{Duality at fixed encoder}\label{sec:duality_fixed_encoder}

In order to derive upper bounds on $F_{e,\mathrm{iso}}^*(\N)$, it is useful to consider the duals of the semidefinite programs obtained in the previous subsection, which we present now.

\begin{lemma}[Dual of the decoder program]\label{lemma:dual_decoder}
    For every isometry $V$,
    \begin{equation}\label{eq:dual_decoder}
        \gamma_{\mathrm{dec}}(V) = \min\left\{\tr(Y) \;\middle|\; Y \in \cL(\cH_B) \textnormal{ Hermitian},\ Y\otimes I_R - B(V) \geq 0\right\}.
    \end{equation}
\end{lemma}

\begin{proof}
    If $H$ is feasible for eq.~\eqref{eq:primal_decoder} and $Y$ for eq.~\eqref{eq:dual_decoder}, then
    \begin{equation}
        \tr(HB(V)) \leq \tr(H(Y\otimes I_R)) = \tr(\tr_R(H)Y) = \tr(Y).
    \end{equation}
    Moreover, $H = \frac{1}{2}I_{BR}$ is strictly feasible for eq.~\eqref{eq:primal_decoder}, and, as $2B(V)$ is a quantum state, $B(V)\leq\frac{1}{2}I_{BR}$, so that $Y = I_B$ is strictly feasible. 
    By Slater's condition, the two values of the programs in eqs.~\eqref{eq:primal_decoder} and~\eqref{eq:dual_decoder} coincide and are attained~\cite{Watrous.2018}.
\end{proof}

\begin{lemma}[Dual of the complementary channel program]\label{lemma:dual_complementary}
    For every isometry $V$,
    \begin{equation}\label{eq:dual_complementary}
        \gamma_{\mathrm{comp}}(V) = \inf\left\{\frac{1}{2}\left(\tr(Y\tau_{ER}(V)) + \mu\right) \;\middle|\;
        \begin{pmatrix} Y & -I \\ -I & Z\end{pmatrix} \geq 0,\ \mu I_E - \frac{1}{2}\tr_R(Z) \geq 0 \right\},
    \end{equation}
    where the infimum is over Hermitian $Y,Z \in \cL(\cH_{ER})$ and $\mu \in \R$.  
    Moreover, the dual has a strictly feasible point independent of $V$: $(Y,Z,\mu) = (2I_{ER}, 2I_{ER}, 3)$.
\end{lemma}

\begin{proof}
    By the dual semidefinite program for the fidelity~\cite[Section~3.2.2]{Watrous.2018}, $F(\rho,\omega)$ is the infimum of $\frac{1}{2}(\tr(Y\rho) + \tr(Z\omega))$ over the convex set $\cC$ of pairs $(Y,Z)$ such that $\begin{psmallmatrix} Y & -I \\ -I & Z\end{psmallmatrix}\geq0$. Hence, $\gamma_{\mathrm{comp}}(V)$ is the maximum over $\sigma\in\D(\cH_E)$ of the infimum over $\cC$ of $\frac{1}{2}(\tr(Y\tau_{ER}(V)) + \tr(Z(\sigma\otimes\frac{I}{2})))$. Since $\D(\cH_E)$ is convex and compact, since $\cC$ is convex, and since this function is continuous and affine in each variable, Sion's minimax theorem~\cite[Corollary~3.3]{Sion.1958} applies (affine functions are both quasi-concave and quasi-convex) and allows us to exchange the maximum and the infimum. Finally,
    \begin{align}
        \max_{\sigma\in\D(\cH_E)}\tr\left(Z\left(\sigma\otimes\tfrac{I}{2}\right)\right) &= \max_{\sigma\in\D(\cH_E)}\tr\left(\tfrac{1}{2}\tr_R(Z)\,\sigma\right) = \lambda_{\max}\left(\tfrac{1}{2}\tr_R(Z)\right)\\
        &= \min\left\{\mu\in\R \;\middle|\; \mu I_E - \tfrac{1}{2}\tr_R(Z)\geq0\right\},
    \end{align}
    where $\lambda_{\max}$ denotes the largest eigenvalue.
\end{proof}

The two formulations are compared in Table~\ref{tab:two_formulations}. The sizes of the positive semidefinite blocks are those of the programs at fixed encoder; they are not the only factor in the cost of the hierarchies of Section~\ref{sec:upper_bounds}.

\begin{table}[htbp]
    \centering
    \renewcommand{\arraystretch}{1.3}
    \begin{tabular}{|l|c|c|}
        \hline
         & Decoder formulation & Decoupling formulation \\
        \hline
        Value at fixed $V$ & $\gamma_{\mathrm{dec}}(V)$ & $\gamma_{\mathrm{comp}}(V)$ \\
        Primal variables & $H$ & $X$, $\sigma$ \\
        Dual variables & $Y$ & $Y$, $Z$, $\mu$ \\
        Positive semidefinite blocks of the dual & $2d_B$ & $4d_E$ and $d_E$ \\
        \hline
    \end{tabular}
    \caption{The two semidefinite programs at fixed encoder.}\label{tab:two_formulations}
\end{table}

To treat both formulations at once in Section~\ref{sec:upper_bounds}, we collect the real and imaginary parts of the coefficients of the dual variables in a vector $y\in\R^p$, and we write both duals as
\begin{equation}\label{eq:generic_dual}
    \gamma(V) = \inf\left\{c(V,y) \;\middle|\; y \in \R^p,\ \A(V,y) \geq 0\right\},
\end{equation}
with $\A(V,y) = Y\otimes I_R - B(V)$ and $c(V,y) = \tr(Y)$ for the decoder formulation, and $\A(V,y) = \begin{psmallmatrix} Y & -I \\ -I & Z\end{psmallmatrix}\oplus\left(\mu I_E - \frac{1}{2}\tr_R(Z)\right)$ and $c(V,y) = \frac{1}{2}(\tr(Y\tau_{ER}(V)) + \mu)$ for the decoupling formulation.

\subsection{Upper bounds: converging hierarchies}\label{sec:upper_bounds}

An upper bound on $F_{e,\mathrm{iso}}^*(\N)$ requires a certificate that is valid simultaneously for \emph{all} encoders. 
We look for dual solutions $y(x)$ that depend polynomially on the real coordinates $x$ of the encoder, and we certify their feasibility with sums of squares, in the spirit of the Lasserre--Parrilo hierarchies of polynomial optimisation~\cite{Lasserre.2001, Parrilo.2003}.

Let us present the real parametrisation of the Stiefel manifold, as well as sum-of-squares polynomial matrices.
We write $V = (u\ v)$ with columns $u = V\ket{0}$ and $v = V\ket{1}$, and we identify $V$ with the real vector $x = (\mathrm{Re}(u), \mathrm{Im}(u), \mathrm{Re}(v), \mathrm{Im}(v)) \in \R^{4d_A}$. We keep writing $B(x)$, $\tau_{ER}(x)$, $\A(x,y)$, $c(x,y)$ and $\gamma(x)$ for the expressions of Sections~\ref{sec:stiefel_sdps} and~\ref{sec:duality_fixed_encoder}, all polynomial in $x$ except $\gamma(x)$; all are defined for all $x\in\R^{4d_A}$ but only have a physical meaning when $x$ corresponds to an isometry. The constraint $V^*V = I_2$ is equivalent to the vanishing of the real and imaginary parts of the coefficients of $V^*V - I_2$, i.e.\ of the four quadratic polynomials
\begin{equation}\label{eq:stiefel_polynomials}
    h_1(x) = \|u\|_{\ell_2}^2 - 1, \quad h_2(x) = \|v\|_{\ell_2}^2 - 1, \quad h_3(x) = \mathrm{Re}\langle u|v \rangle, \quad h_4(x) = \mathrm{Im}\langle u|v\rangle.
\end{equation}
In this representation with real coordinates, the Stiefel manifold is 
\begin{equation}\label{eq:real_param_Stiefel}
    K = \{x \in \R^{4d_A} \mid  h_j(x) = 0,\ j \in [4]\}.
\end{equation}
Throughout, for $x \in \R^{4d_A}$, the $4d_A$ real coordinates $x_1,\dots,x_{4d_A}$ of $x$ are treated as indeterminates.
A \emph{polynomial matrix} $S(x)$ is a matrix whose coefficients are complex polynomials in $x_1,\dots,x_{4d_A}$, and it is Hermitian if $S(x)^* = S(x)$ for all $x\in\R^{4d_A}$. It is a \emph{sum of squares}, or SOS, if $S(x) = \sum_\ell W_\ell(x)^*W_\ell(x)$ for finitely many polynomial matrices $W_\ell(x)$.
For $1\times1$ matrices, we recover SOS polynomials. 
An SOS matrix is positive semidefinite for all $x\in\R^{4d_A}$, since each term $W_\ell(x)^*W_\ell(x)$ is.

SOS matrices of bounded degree are parametrised by positive semidefinite matrices. 
Let $z_k(x)$ be the column vector whose entries are the $\binom{4d_A+k}{k}$ monomials $x^\alpha = x_1^{\alpha_1}\cdots x_{4d_A}^{\alpha_{4d_A}}$ of degree at most $k$, listed in a fixed order, e.g.\ $z_1(x) = (1, x_1,\dots,x_{4d_A})^T$. 
An $n\times n$ SOS matrix of degree at most $2k$ can be written as $(z_k(x)\otimes I_n)^*Q\,(z_k(x)\otimes I_n)$, where $Q\geq0$ is a Gram matrix~\cite{Choi.1995,Laurent.2009,Scherer.2006}.
Hence, an SOS constraint of bounded degree is a semidefinite constraint on $Q$~\cite{Parrilo.2003, Scherer.2006}.

Certifying, for all $V \in \St(d_A,2)$, that $\gamma(V)\leq t$, with $\gamma(V)$ as in eq.~\eqref{eq:generic_dual}, is achieved by exhibiting, for every encoder $x\in K$, where $K$ is the real parametrisation of the Stiefel manifold in eq.~\eqref{eq:real_param_Stiefel}, a dual solution $y(x)$ with $\A(x,y(x))\geq0$ and $c(x,y(x))\leq t$. 
Our hierarchy restricts this search to dual solutions $y(x)$ that depend polynomially on $x$, with degree at most $2r$ at level $r$.
It then remains to check that the conditions $\A(x,y(x))\geq0$ and $c(x,y(x))\leq t$ hold on the whole Stiefel manifold. 
This is a positivity condition for polynomials over the infinite set $K$, which cannot be verified by evaluating it at finitely many encoders, and deciding such conditions is \NP-hard in general~\cite{Murty.1987}.
We replace it by a stronger algebraic condition, which can be checked by a semidefinite program: $\A(x,y(x))$ and $t - c(x,y(x))$ should be sums of squares, up to polynomial multiples of the polynomials $(h_j)_{j \in [4]}$ of eq.~\eqref{eq:stiefel_polynomials}, whose common zeros are exactly the points of $K$.
Minimising $t$ jointly over $y(x)$ and these algebraic certificates gives an upper bound $U_r$ at each level $r$, and increasing $r$ enlarges both the set of dual solutions and the set of certificates, thus tightening the upper bound as the level of the hierarchy grows.

We say that a Hermitian polynomial matrix $M(x)$ is \emph{SOS modulo the isometry constraints}, with degree at most $2d$, if
\begin{equation}
    M(x) = S(x) + \sum_{j=1}^4h_j(x)A_j(x)
\end{equation}
for an SOS matrix $S(x)$ and Hermitian polynomial matrices $(A_j(x))_{j \in [4]}$, where each term has degree at most $2d$. Then $M(x)\geq0$ for all $x\in K$, since the polynomials $h_j$ vanish on $K$ and $S(x)\geq0$. 
The matrices $A_j$ act as polynomial Lagrange multipliers for the equality constraints $h_j = 0$ defining $K$.
Note that they have no sign constraint.

\begin{definition}[Hierarchy of upper bounds]\label{def:generic_hierarchy}
    Let $\A$ and $c$ be given by one of the two duals of Lemmas~\ref{lemma:dual_decoder} and~\ref{lemma:dual_complementary}, written as in eq.~\eqref{eq:generic_dual}. 
    For an integer $r\geq1$, $U_r$ is the infimum of $t\in\R$ such that there exists a vector $y(x)$ of real polynomials of degree at most $2r$ for which $\A(x,y(x))$ and $t - c(x,y(x))$ are SOS modulo the isometry constraints, with degree at most $2r+2$, i.e.\
    \begin{align}
        \A(x,y(x)) &= S(x) + \sum_{j=1}^4 h_j(x)A_j(x), \label{eq:identity_constraint}\\
        t - c(x,y(x)) &= s(x) + \sum_{j=1}^4h_j(x)b_j(x), \label{eq:identity_objective}
    \end{align}
    with $S$ an SOS matrix, $s$ an SOS polynomial, $A_j$ Hermitian polynomial matrices and $b_j$ real polynomials. We let $U_r = +\infty$ if there is no such $t$.
\end{definition}

The degree bound $2r+2$ accounts for the coefficients of $\A$ and $c$, which have degree at most $2$ in $x$. By the discussion above, a feasible $t$ satisfies $\A(x,y(x))\geq0$ and $c(x,y(x))\leq t$ for all $x\in K$, i.e.\ $y(x)$ is a feasible dual solution for every encoder.
Computing $U_r$ is a semidefinite program: the unknowns are $t$, the coefficients of $y$, $A_j$ and $b_j$, and the Gram matrices of $S$ and $s$, and equating the coefficients of each monomial in eqs.~\eqref{eq:identity_constraint} and~\eqref{eq:identity_objective} gives linear constraints on these unknowns. 
In the decoupling formulation, $\A$ is block diagonal, and eq.~\eqref{eq:identity_constraint} can equivalently be imposed block by block, since the diagonal blocks of an SOS matrix are SOS and a direct sum of SOS matrices is SOS.

For the decoder formulation, we call the resulting hierarchy the \emph{decoder hierarchy} and denote its value at level $r$ by $U_r^{\mathrm{dec}}$: the unknowns are $t$ and a Hermitian polynomial matrix $Y(x)$ of size $d_B$ and, by eq.~\eqref{eq:dual_decoder}, the identities read
\begin{align}
    Y(x)\otimes I_R - B(x) &= S(x) + \sum_{j=1}^4h_j(x)A_j(x),\\
    t - \tr(Y(x)) &= s(x) + \sum_{j=1}^4h_j(x)b_j(x).
\end{align}
For the decoupling formulation, we call it the \emph{decoupling hierarchy} and denote its value at level $r$ by $U_r^{\mathrm{comp}}$: the unknowns are $t$ and Hermitian polynomial matrices $Y(x),Z(x)$ of size $2d_E$ and a real polynomial $\mu(x)$, and, by eq.~\eqref{eq:dual_complementary}, the identities read
\begin{align}
    \begin{pmatrix} Y(x) & -I \\ -I & Z(x)\end{pmatrix} &= S_1(x) + \sum_{j=1}^4h_j(x)A_{1,j}(x),\\
    \mu(x)I_E - \frac{1}{2}\tr_R(Z(x)) &= S_2(x) + \sum_{j=1}^4h_j(x)A_{2,j}(x),\\
    t - \frac{1}{2}\left(\tr(Y(x)\tau_{ER}(x)) + \mu(x)\right) &= s(x) + \sum_{j=1}^4h_j(x)b_j(x),
\end{align}
where $S_1,S_2$ are SOS matrices and $A_{1,j},A_{2,j}$ are Hermitian polynomial matrices, with the same degree bound as in Definition~\ref{def:generic_hierarchy}.

\begin{proposition}[Validity at every level]\label{prop:hierarchy_validity}
    Let $\Gamma = \max_{x\in K}\gamma(x)$ with $\gamma$ as in eq.~\eqref{eq:generic_dual}. For all $r\geq1$, $\Gamma \leq U_r$. In particular,
    \begin{equation}
        F_{e,\mathrm{iso}}^*(\N) \leq \min\left\{1,\ U_r^{\mathrm{dec}},\ \left(U_r^{\mathrm{comp}}\right)^2\right\},
    \end{equation}
    and eq.~\eqref{eq:bounds_general_encoders} gives the corresponding bound on $F_e^*(\N)$.
\end{proposition}

\begin{proof}
    Let $t$ be feasible at level $r$, with $y(x)$ and the certificates of Definition~\ref{def:generic_hierarchy}, and let $x\in K$. Since $x\in K$, we have $h_j(x) = 0$ for all $j$, so that eqs.~\eqref{eq:identity_constraint} and~\eqref{eq:identity_objective} evaluated at $x$ reduce to
    \begin{equation}
        \A(x,y(x)) = S(x)\geq0, \qquad t - c(x,y(x)) = s(x)\geq0,
    \end{equation}
    as SOS matrices and polynomials are nonnegative. 
    Hence $y(x)$ is a feasible point of the dual program of eq.~\eqref{eq:generic_dual} at $x$, with value $c(x,y(x))\leq t$.
    As $\gamma(x)$ is the infimum of the dual values, $\gamma(x)\leq t$.
    This holds for all $x\in K$, so that $\Gamma\leq t$, and taking the infimum over feasible $t$ gives $\Gamma\leq U_r$.

    For the inequality on $F_{e,\mathrm{iso}}^*(\N)$, we apply this to the two formulations. 
    By eq.~\eqref{eq:two_stiefel_sdps}, $\Gamma = F_{e,\mathrm{iso}}^*(\N)$ for the decoder hierarchy, which gives $F_{e,\mathrm{iso}}^*(\N)\leq U_r^{\mathrm{dec}}$, and $\Gamma = \sqrt{F_{e,\mathrm{iso}}^*(\N)}$ for the decoupling hierarchy, which gives $\sqrt{F_{e,\mathrm{iso}}^*(\N)}\leq U_r^{\mathrm{comp}}$.
    Since both sides of the latter are nonnegative, squaring gives $F_{e,\mathrm{iso}}^*(\N)\leq(U_r^{\mathrm{comp}})^2$. 
    Finally, $F_{e,\mathrm{iso}}^*(\N)\leq1$ as it is an entanglement fidelity.
\end{proof}

To prove that our hierarchies actually converge to the maximal entanglement fidelity, we will use Putinar's Positivstellensatz~\cite{Putinar.1993} to construct arbitrarily tight certificates that are SOS modulo the isometry constraints.

\begin{theorem}[Positivstellensatz of Putinar and its matrix version{\cite{Putinar.1993,Scherer.2006}}]\label{thm:putinar}
    Let $q_1,\ldots,q_s\in\R[x_1,\ldots,x_d]$, and let
    \begin{equation*}
    Q=\{x\in\R^d \mid q_i(x)\geq 0,~i\in[s]\}.
    \end{equation*}
    Suppose that, for some $\Theta>0$,
    \begin{equation}\label{eq:archimedian_condition}
    \Theta-\|x\|_{\ell_2}^2 = \sigma_0+\sum_{i=1}^s \sigma_i q_i,
    \end{equation}
    with $\sigma_0,\ldots,\sigma_s$ sums of squares of real polynomials.
    Then every polynomial $p\in\R[x_1,\ldots,x_d]$ that is strictly positive on $Q$ admits a representation
    \begin{equation}\label{eq:putinar_sos_decoposition}
    p=\sigma_0'+\sum_{i=1}^s \sigma_i' q_i,
    \end{equation}
    where the $\sigma_i'$ are sums of squares.
    Likewise, every real symmetric polynomial matrix $P(x)$ that is positive definite for all $x\in Q$ admits a representation
    \begin{equation}\label{eq:putinar_matrix}
    P=S_0+\sum_{i=1}^s q_i S_i,
    \end{equation}
    where the $S_i$ are sum-of-squares polynomial matrices.
\end{theorem}

\begin{theorem}[Convergence of the hierarchies]\label{thm:generic_convergence}
    Let $\Gamma = \max_{x\in K}\gamma(x)$ with $\gamma$ as in eq.~\eqref{eq:generic_dual}, and let $(U_r)_{r\geq1}$ be the hierarchy of Definition~\ref{def:generic_hierarchy}. Then, for all $r \geq 1$,
    \begin{equation}
        \Gamma \leq U_{r+1} \leq U_r, \qquad\textnormal{and}\qquad \lim_{r\to\infty}U_r = \Gamma.
    \end{equation}
\end{theorem}

\begin{proof}
    The inequality $\Gamma\leq U_r$ is Proposition~\ref{prop:hierarchy_validity}.
    Moreover, a certificate feasible at level $r$ is feasible at level $r+1$, so that $U_{r+1}\leq U_r$. 
    It remains to show that, for every $t>\Gamma$, some level satisfies $U_r\leq t$.

    We first construct a family of strict dual solutions.
    For the chosen dual formulation, fix $y_0$ independently of $x$: take $Y=I_B$ for the decoder dual, and $(Y,Z,\mu)=(2I_{ER},2I_{ER},3)$ for the decoupling dual as shown in Lemma~\ref{lemma:dual_complementary}.
    In the first case, $\A(x,y_0)=I_{BR}-B(x)\geq I_{BR}/2$ for every $x\in K$; in the second case, both blocks of $\A(x,y_0)$ are bounded below by the identity.
    Thus $\A(x,y_0)>0$ uniformly on $K$.

    Fix $x_0\in K$. 
    Since $\gamma(x_0)<t$, there is a dual feasible point $y_1$ with $c(x_0,y_1)<t$. 
    Then, for all $0 < \lambda \leq 1$, the point $y_{x_0}=(1-\lambda)y_1 + \lambda y_0$ is strictly feasible in the sense that $\A(x_0,y_{x_0})>0$ and, for $\lambda$ small enough, we have
    \begin{equation}
    c(x_0,y_{x_0}) = (1-\lambda)c(x_0,y_1) + \lambda c(x_0,y_0) < t.
    \end{equation}
    Let $\varepsilon_{x_0}, \delta_{x_0} > 0$ be such that $\A(x_0,y_{x_0}) > \varepsilon_{x_0} I$ and $c(x_0,y_{x_0}) < t - \delta_{x_0}$.
    
    By continuity of $c(\cdot,y_{x_0})$ and $\A(\cdot,y_{x_0})$, these latter strict inequalities persist on a neighbourhood of $x_0$ in $K$, which we denote $O_{x_0}$.
    The neighbourhoods $O_{x_0}$ as $x_0$ ranges over $K$ form an open cover of the compact set $K$, and for each $x_0 \in K$, there are $y_{x_0}$ and $\varepsilon_{x_0}, \delta_{x_0} > 0$ such that, for all $x \in O_{x_0}$, $\A(x,y_{x_0}) > \varepsilon_{x_0}I$ and $c(x,y_{x_0})<t - \delta_{x_0}$.
    Choose a finite subcover $O_{x_1},\ldots,O_{x_N}$ of $K$.
    By standard results of topology, see~\cite{Munkres.2000}, there exist continuous functions $\varphi_i:K\to[0,1]$ with $\operatorname{supp}\varphi_i\subseteq O_{x_i}$ and $\sum_{i=1}^N\varphi_i=1$ on $K$ (the partition-of-unity theorem~\cite[Theorem~36.1]{Munkres.2000}).
    Let $y_c : K \to \R^p$ be defined as
    \begin{equation*}
        y_c(x)=\sum_{i=1}^N\varphi_i(x)y_{x_i}.
    \end{equation*}
    By the Stone--Weierstrass theorem, each real-valued component of $y_c : K \to \R^p$ can be uniformly approximated by a real polynomial, which yields a polynomial vector $y_p(x)$.
    Since $\A$ and $c$ are affine in $y$, $y_c$ satisfies for all $x \in K$,
   \begin{equation}
      \A(x,y_c(x)) > \varepsilon I, \quad t-c(x,y_c(x)) > \delta,
   \end{equation}
   with $\varepsilon = \min_{i \in [N]} \varepsilon_{x_i}$ and $\delta = \min_{i \in [N]} \delta_{x_i}$.
   Hence, if the polynomial approximation $y_p(x)$ is chosen sufficiently accurate, it preserves the strict positivity of $\A(x,y_c(x))$ and of $t-c(x,y_c(x))$, that is 
   \begin{equation*}
     \A(x,y_p(x))>0, \qquad t-c(x,y_p(x))>0 \quad\text{for all }x\in K.
   \end{equation*}

    It now suffices to show that $\A(x,y_p(x))$ and $t-c(x,y_p(x))$ are SOS modulo the isometry constraints. 
    Regard $K$ as the set of $x \in \R^{4d_A}$ satisfying the polynomial inequalities $h_j(x)\geq0$ and $-h_j(x)\geq0$, for $j\in[4]$. 
    The set $K$ satisfies the condition of eq.~\eqref{eq:archimedian_condition}, since
    \begin{equation*}
        3-\|x\|_{\ell_2}^2=1-h_1(x)-h_2(x),
    \end{equation*}
    where, in the notation of eq.~\eqref{eq:archimedian_condition}, $\Theta=3$, $\sigma_0=\sigma_1=\sigma_2 = 1$ are SOS, the other $\sigma_i$ are $0$, and $q_1 = -h_1$, $q_2 = -h_2$.
    Putinar's Positivstellensatz~\cite{Putinar.1993} therefore applies to the polynomial $t-c(x,y_p(x))$, which is strictly
    positive on $K$. 
    Its matrix version~\cite{Scherer.2006} applies to the polynomial matrix $\A(x,y_p(x))$, which is positive definite on $K$ (using realification for Hermitian matrices\footnote{A Hermitian matrix $M = M_R + iM_I$ is positive definite if and only if its realification $\begin{psmallmatrix} M_R & -M_I \\ M_I & M_R\end{psmallmatrix}$ is, and a certificate for the realification is transferred back to $M$ by $X\mapsto w^*Xw$ with $w = \frac{1}{\sqrt{2}}\begin{psmallmatrix} I \\ -iI\end{psmallmatrix}$, which maps SOS matrices to SOS matrices.}). The SOS multipliers $\sigma_j^{\pm}$ of the inequalities $\pm h_j \geq 0$ combine into $b_j = \sigma_j^+ - \sigma_j^-$, and similarly for the matrix multipliers $A_j$.
    We obtain finite-degree identities
    \begin{align*}
        \A(x,y_p(x)) &= S(x)+\sum_{j=1}^4 h_j(x)A_j(x),\\
        t-c(x,y_p(x)) &= s(x)+\sum_{j=1}^4 h_j(x)b_j(x),
    \end{align*}
    where $S$ is an SOS matrix, $s$ is an SOS polynomial, $A_j$ are Hermitian polynomial matrices and $b_j$ are real polynomials.
    These are exactly the identities of Definition~\ref{def:generic_hierarchy}.
    Their degrees are finite, so they are feasible at some sufficiently large level $r$. 
    Thus $U_r\leq t$.
    Since $t>\Gamma$ is arbitrary, $\lim_{r\to\infty}U_r = \Gamma$.
\end{proof}

Theorem~\ref{thm:generic_convergence} and eq.~\eqref{eq:two_stiefel_sdps} therefore yield the following.

\begin{corollary}\label{cor:hierarchies_converge}
    For every channel $\N$, the sequences $(U_r^{\mathrm{dec}})_{r\geq1}$ and $((U_r^{\mathrm{comp}})^2)_{r\geq1}$ are non-increasing upper bounds on $F_{e,\mathrm{iso}}^*(\N)$, and
    \begin{equation}
        \lim_{r\to\infty}U_r^{\mathrm{dec}} = \lim_{r\to\infty}\left(U_r^{\mathrm{comp}}\right)^2 = F_{e,\mathrm{iso}}^*(\N).
    \end{equation}
\end{corollary}
Applying this corollary to $\N\circ\tr_C$, with $\dim\cH_C=2$, also yields converging upper bounds on $F_e^*(\N)$, as discussed at the beginning of Section~\ref{sec:bounds}.

We conclude with the following remark on the complexity of these hierarchies.
The proof of Theorem~\ref{thm:generic_convergence} gives no bound on the level needed to reach a given precision, and it does not establish finite convergence of the hierarchies.
This is compatible with the hardness of Theorem~\ref{thm:NP_completeness_MaxEntFidelity}. 
For a fixed $r$, the Gram matrices have size polynomial in $d_A$, $d_B$ and $d_E$. 
If a fixed level separated, uniformly over all channels and with a certified numerical resolution, the two cases of eq.~\eqref{eq:NP_hardness_gap} at the precision $\Omega(1/d_A^3)$, it would decide an \NP-hard promise problem in polynomial time. 
Hence no fixed level does so unless $\P = \NP$.
This hardness result concerns the global optimisation over encoders, rather than the semidefinite programming formulations at fixed encoder.

\subsection{Numerical illustration}\label{sec:numerics}

We illustrate the semidefinite programs and the hierarchies of the previous subsections by applying them to independent and identically distributed copies of the depolarising and amplitude damping channels, respectively denoted $\D_p$ and $\A_{\eta}$.
The numerical examples of three copies of the depolarising and amplitude damping channels were also considered in~\cite{Kossmann.2025}, where the symmetries of these channels were exploited to evaluate the hierarchy of~\cite{Berta.2022}.
Here, we investigate the performance of alternative hierarchies based on polynomial optimisation and additionally consider five copies of the depolarising channel and four copies of the amplitude damping channel.

Recall that for $p \in [0,1]$ and $x \in \C^{2 \times 2}$,
\begin{equation}
    \D_p(x) = (1-p)x + p\,\tr(x)\frac{I}{2}.
\end{equation}

The amplitude damping channels are defined, for $\eta \in [0,1]$, by their Kraus operators
\begin{align}
    A_1 &=  
    \begin{pmatrix} 1 & 0 \\ 0 & \sqrt{1-\eta} \end{pmatrix},
    & A_2&=
    \begin{pmatrix}
        0 & \sqrt{\eta} \\ 0 & 0
    \end{pmatrix}.
\end{align}

We first compute the lower bounds of Section~\ref{sec:stiefel_sdps} on three independent and identically distributed copies of the depolarising channel, i.e.\ $\D_p^{\otimes 3}$. 
We find that these lower bounds coincide, up to numerical precision, with the maximum entanglement fidelity reached by the strategies encoding all information in a single physical qubit. 
Such strategies, for instance the encoder $V = \ketbra{000}{0} + \ketbra{100}{1}$, for which $(V\otimes I_R)\ket{\Phi} = \tfrac{1}{\sqrt{2}}(\ket{0000} + \ket{1001})$, reach the fidelity $1-3p/4$.

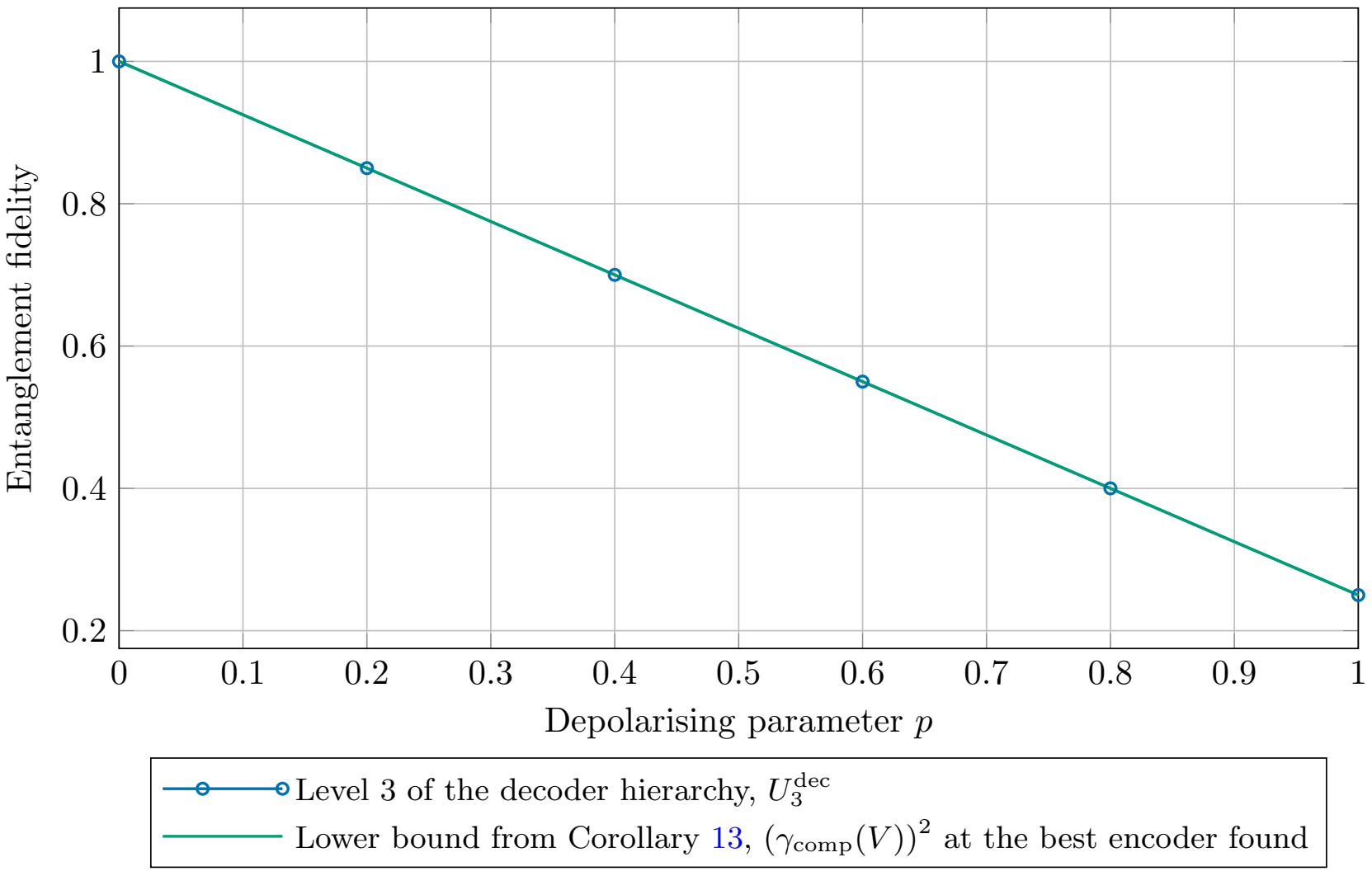
\begin{figure}[htbp]
    \centering

\begin{tikzpicture}[scale=0.8]
\begin{axis}[
    xmin=0,
    xmax=1,
    width=14cm,
    height=8cm,
    xlabel={Depolarising parameter $p$},
    ylabel={Entanglement fidelity},
    accessible legend,
    grid=major
]

\addplot[curve decoder, mark=o, mark size=1.6pt, mark repeat=2, mark options={solid}] coordinates {
(0.0, 1.0)
(0.1, 0.925000000059024)
(0.2, 0.8500000077219999)
(0.3, 0.7750000000550483)
(0.4, 0.7000000000369349)
(0.5, 0.6250000007280246)
(0.6, 0.550000000000197)
(0.7, 0.47500000011508137)
(0.8, 0.4000000000042817)
(0.9, 0.3250000000000236)
(1.0, 0.25)
};
\addlegendentry{Level $3$ of the decoder hierarchy, $U^{\mathrm{dec}}_3$}

\addplot[curve lower bound, mark=none] coordinates {
(0.00, 1.000000)
(0.05, 0.962500)
(0.10, 0.925000)
(0.15, 0.887500)
(0.20, 0.850000)
(0.25, 0.812500)
(0.30, 0.775000)
(0.35, 0.737500)
(0.40, 0.700000)
(0.45, 0.662500)
(0.50, 0.625000)
(0.55, 0.587500)
(0.60, 0.550000)
(0.65, 0.512500)
(0.70, 0.475000)
(0.75, 0.437500)
(0.80, 0.400000)
(0.85, 0.362500)
(0.90, 0.325000)
(0.95, 0.287500)
(1.00, 0.250000)
};
\addlegendentry{Lower bound from Corollary~\ref{coro:SDP_rank}, $\left(\gamma_{\mathrm{comp}}(V)\right)^2$ at the best encoder found}

\end{axis}
\end{tikzpicture}
\caption{Entanglement fidelity with isometric encoders for $\D_p^{\otimes 3}$, as a function of the depolarising parameter $p$. The upper bound (level~$3$ of the decoder hierarchy) and the lower bound (Corollary~\ref{coro:SDP_rank} at the best encoder found) coincide, up to numerical precision, with the single-site value $1-3p/4$.}\label{fig:depol_3_copies}
\end{figure}

We also run the upper bound hierarchies of Section~\ref{sec:upper_bounds} on this number of copies and find that our bounds are actually numerically tight.
Therefore, with three independent and identically distributed copies of the depolarising channel, it is not possible, with isometric encoders, to significantly improve the entanglement fidelity compared to having a single copy, which is a numerical strengthening of the well-known fact that there is no three-qubit code correcting an arbitrary single-qubit error~\cite{Ekert.1996}. These numerical results are shown in Figure~\ref{fig:depol_3_copies}.

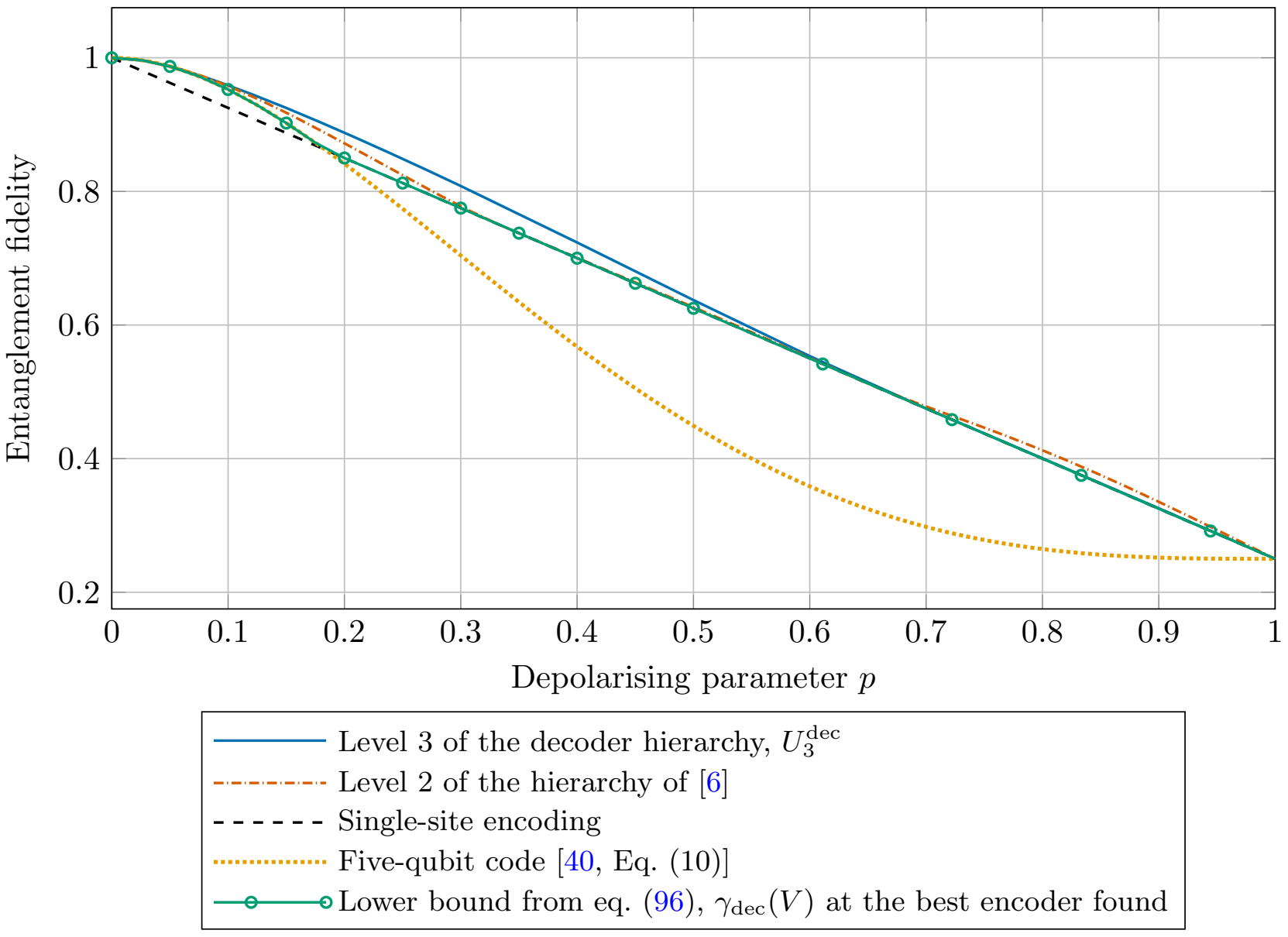
\begin{figure}[htbp]
\centering
\begin{tikzpicture}[scale=0.8]
\begin{axis}[
    xmin=0,
    xmax=1,
    width=14cm,
    height=8cm,
    xlabel={Depolarising parameter $p$},
    ylabel={Entanglement fidelity},
    accessible legend,
    grid=major,
]

\addplot[curve decoder] coordinates {
(0.0, 1.0)
(0.03, 0.995186096812328)
(0.06, 0.982389569049464)
(0.09, 0.9651014406647348)
(0.12, 0.9457349318468176)
(0.15, 0.9249441002398616)
(0.18, 0.9029475765604223)
(0.21, 0.8801372006048501)
(0.24, 0.8566688156837395)
(0.27, 0.8326482640196498)
(0.3, 0.8080997135596136)
(0.4,0.7235465417304777)
(0.5,0.6373308210368536)
(0.6,0.5534701906977042)
(0.7,0.475053068387438)
(0.8,0.4004346632446398)
(0.9,0.3256626228991512)
(1.0,0.25)
};
\addlegendentry{Level $3$ of the decoder hierarchy, $U_3^{\mathrm{dec}}$}

\addplot[curve berta]
coordinates {
(0.0, 1.0)
(0.0256410256410256, 0.99652955673391)
(0.0512820512820512, 0.987086920619005)
(0.0769230769230769, 0.9731583455838492)
(0.1025641025641025, 0.9559446151942226)
(0.1282051282051282, 0.9362108034916938)
(0.1538461538461538, 0.9144578838278234)
(0.1794871794871795, 0.8911968412775337)
(0.2051282051282051, 0.8671786756073725)
(0.2307692307692307, 0.8427584057380462)
(0.2564102564102564, 0.8182876363267881)
(0.282051282051282, 0.7940768404077629)
(0.3076923076923077, 0.7708982787136182)
(0.3333333333333333, 0.7500000015384769)
(0.358974358974359, 0.730939769101588)
(0.3846153846153846, 0.7119718147964509)
(0.4102564102564102, 0.6930620684401201)
(0.4358974358974359, 0.6741728643638774)
(0.4615384615384615, 0.6552606866902047)
(0.4871794871794871, 0.6362758330328531)
(0.5128205128205128, 0.617168675325011)
(0.5384615384615384, 0.5978997169889236)
(0.5641025641025641, 0.5784471907424817)
(0.5897435897435898, 0.5588157692860884)
(0.6153846153846154, 0.5390556807271276)
(0.641025641025641, 0.5193134371000105)
(0.6666666666666666, 0.5000000004642403)
(0.6923076923076923, 0.4829536222815063)
(0.717948717948718, 0.4666626977429263)
(0.7435897435897436, 0.4504987170584524)
(0.7692307692307692, 0.4337176397318306)
(0.7948717948717948, 0.4161354484807819)
(0.8205128205128205, 0.3977050155809809)
(0.8461538461538461, 0.3783886025031974)
(0.8717948717948718, 0.3582766905155532)
(0.8974358974358974, 0.3374799795533367)
(0.923076923076923, 0.3161211245388211)
(0.9487179487179488, 0.2943297496017896)
(0.9743589743589745, 0.2722413205071378)
(1.0, 0.2500000000004495)
};
\addlegendentry{Level $2$ of the hierarchy of~\cite{Berta.2022}}

\addplot[curve single site, domain=0:1, samples=100] {1 - 0.75*x};
\addlegendentry{Single-site encoding}

\addplot[curve polynomial, domain=0:1, samples=100] {1 - 5.625*x^2 + 9.375*x^3 - 5.625*x^4 + 1.125*x^5};
\addlegendentry{Five-qubit code~\cite[Eq.~(10)]{Reimpell.2005}}

\addplot[curve lower bound]
coordinates {
(0, 1.00000000)
(0.025, 0.99662867)
(0.05, 0.98707457)
(0.075, 0.97213914)
(0.1, 0.95257375)
(0.125, 0.92908096)
(0.15, 0.90231590)
(0.175, 0.87288753)
(0.2, 0.85000000)
(0.225, 0.83125000)
(0.25, 0.81250000)
(0.275, 0.79375000)
(0.3, 0.77500000)
(0.325, 0.75625000)
(0.35, 0.73750000)
(0.375, 0.71875000)
(0.4, 0.70000000)
(0.425, 0.68125000)
(0.45, 0.66250000)
(0.475, 0.64375000)
(0.5, 0.62500000)
(0.555556, 0.58333333)
(0.611111, 0.54166667)
(0.666667, 0.50000000)
(0.722222, 0.45833333)
(0.777778, 0.41666667)
(0.833333, 0.37500000)
(0.888889, 0.33333333)
(0.944444, 0.29166667)
(1, 0.25000000)
};
\addlegendentry{Lower bound from eq.~\eqref{eq:primal_decoder}, $\gamma_{\mathrm{dec}}(V)$ at the best encoder found}

\end{axis}
\end{tikzpicture}
\caption{Entanglement fidelity with isometric encoders for $\D_p^{\otimes 5}$, as a function of the depolarising parameter $p$. Upper bounds: level~$3$ of the decoder hierarchy and level~$2$ of the hierarchy of~\cite{Berta.2022}. Lower bounds: the five-qubit code~\cite[Eq.~(10)]{Reimpell.2005}, single-site encoding, and eq.~\eqref{eq:primal_decoder} at the best encoder found. The best upper and lower bounds differ by less than $2 \cdot 10^{-3}$ for $p \leq 0.05$ and for $p \geq 0.35$, and by about $0.02$ around $p = 0.2$.}\label{fig:five_copies_depol}
\end{figure}

We then move on to applying our optimisation programs to five independent and identically distributed copies of the depolarising channel, i.e.\ $\D_p^{\otimes 5}$.
This is the first number of copies for which a quantum error-correcting code is known, namely the \emph{five-qubit code}~\cite{Laflamme.1996,Bennett.1996}.
In Figure~\ref{fig:five_copies_depol}, we compare the lower bounds given by the decoder program of eq.~\eqref{eq:primal_decoder}, evaluated at the best encoder found, with the polynomial of~\cite[Eq.~(10)]{Reimpell.2005}, which gives the entanglement fidelity reached by the five-qubit code.
We recover the results of~\cite{Reimpell.2005}, that is, we did not find better isometric encodings than the five-qubit code for $p$ up to approximately $0.18$, nor did we find isometric encodings performing better than the naive single-site encoding for higher values of $p$.

On the upper bounds side, we compare the second level of the hierarchy in~\cite{Berta.2019, Berta.2022} with the third level of the decoder hierarchy, $U_3^{\mathrm{dec}}$.
Both are tight for small values of $p$, for $p \leq 0.05$, but differ quite substantially for values of $p$ above $0.1$.
Indeed, the hierarchy of~\cite{Berta.2019, Berta.2022} has two lobes, while the decoder hierarchy presents only one.
For $p \in [0.7,1]$, the decoder hierarchy is tight while the one of~\cite{Berta.2019, Berta.2022} has a lobe. 
On the contrary, for $p \in [0.3,0.65]$, it is the decoder hierarchy that has a lobe and the one of~\cite{Berta.2019, Berta.2022} which is tight.
Overall, the combination of both leaves a gap with the best lower bounds only for $p \in [0.1,0.3]$, and neither is strictly better than the other.

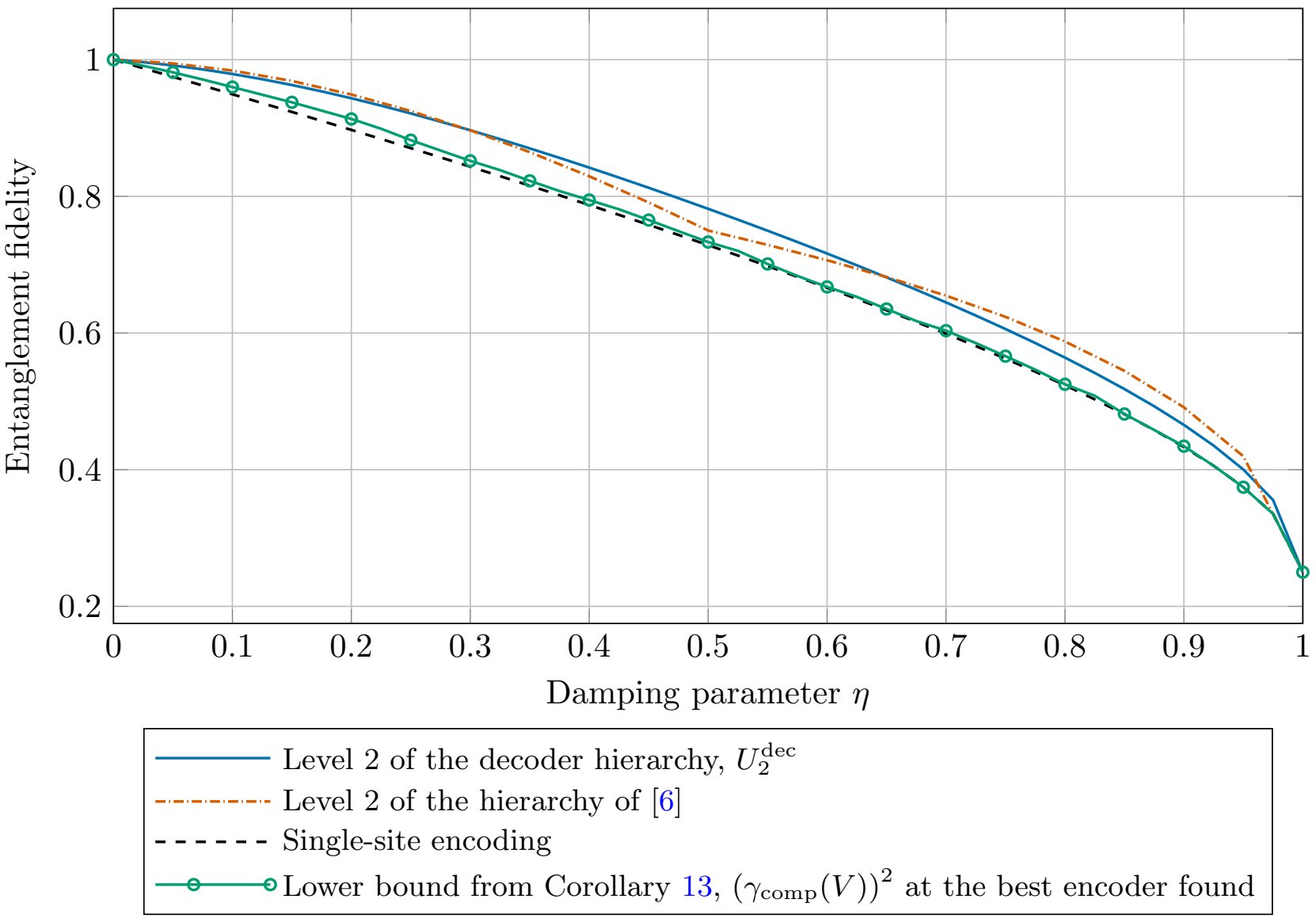
\begin{figure}[htbp]
\centering
\begin{tikzpicture}[scale=0.8]
    \begin{axis}[
    xmin=0,
    xmax=1,
    width=14cm,
    height=8cm,
    xlabel={Damping parameter $\eta$},
    ylabel={Entanglement fidelity},
    accessible legend,
    grid=major,
]

    \addplot[curve decoder]
    coordinates {
    (0.000, 1.000000)
    (0.025, 0.996294)
    (0.050, 0.991533)
    (0.075, 0.985759)
    (0.100, 0.979035)
    (0.125, 0.971408)
    (0.150, 0.962912)
    (0.175, 0.953611)
    (0.200, 0.943527)
    (0.225, 0.932733)
    (0.250, 0.921289)
    (0.275, 0.909256)
    (0.300, 0.896700)
    (0.325, 0.883638)
    (0.350, 0.870153)
    (0.375, 0.856277)
    (0.400, 0.842038)
    (0.425, 0.827437)
    (0.450, 0.812523)
    (0.475, 0.797282)
    (0.500, 0.781738)
    (0.525, 0.765870)
    (0.550, 0.749677)
    (0.575, 0.733158)
    (0.600, 0.716294)
    (0.625, 0.699041)
    (0.650, 0.681394)
    (0.675, 0.663313)
    (0.700, 0.644747)
    (0.725, 0.625601)
    (0.750, 0.605835)
    (0.775, 0.585324)
    (0.800, 0.563967)
    (0.825, 0.541598)
    (0.850, 0.517977)
    (0.875, 0.492797)
    (0.900, 0.465518)
    (0.925, 0.435233)
    (0.950, 0.400198)
    (0.975, 0.355516)
    (1.000, 0.250000)
    };
    \addlegendentry{Level $2$ of the decoder hierarchy, $U_2^{\mathrm{dec}}$}

\addplot[curve berta]
    coordinates {
(0.0, 1.0)
(0.05, 0.9944697697360093)
(0.1, 0.984020589872094)
(0.15, 0.9687945974898413)
(0.2, 0.9489766809807441)
(0.25, 0.924809224626848)
(0.3, 0.8965902277322442)
(0.35, 0.8646534893867088)
(0.4, 0.8293488212932476)
(0.45, 0.7910177152850552)
(0.5, 0.750000412117801)
(0.55, 0.7289570841992761)
(0.6, 0.7064724331037643)
(0.65, 0.6819418887567392)
(0.7, 0.6546296643593001)
(0.75, 0.62359551291136)
(0.8, 0.5875532553571587)
(0.85, 0.5445685282321275)
(0.9, 0.49124707656249744)
(0.95, 0.41951885489271723)
(1.0, 0.25000000000711137)
    };
\addlegendentry{Level $2$ of the hierarchy of~\cite{Berta.2022}}

\addplot[curve single site]
    coordinates {
(0.0, 1.0)
(0.025, 0.9874604414532875)
(0.05, 0.974839717240448)
(0.075, 0.9621346015417835)
(0.1, 0.9493416490252569)
(0.125, 0.9364571733467425)
(0.15, 0.9234772228646444)
(0.175, 0.9103975531146237)
(0.2, 0.8972135954999578)
(0.225, 0.8839204215414752)
(0.25, 0.8705127018922193)
(0.275, 0.85698465914816)
(0.3, 0.8433300132670378)
(0.325, 0.8295419181288747)
(0.35, 0.8156128874149274)
(0.375, 0.8015347075210476)
(0.4, 0.7872983346207417)
(0.425, 0.7728937722025774)
(0.45, 0.7583099243547831)
(0.475, 0.7435344186547359)
(0.5, 0.7285533905932737)
(0.525, 0.7133512188022556)
(0.55, 0.6979101966249686)
(0.575, 0.6822101202601324)
(0.6, 0.6662277660168379)
(0.625, 0.6499362178478972)
(0.65, 0.6333039891549809)
(0.675, 0.6162938562747844)
(0.7, 0.598861278752583)
(0.725, 0.5809522120425378)
(0.75, 0.5625)
(0.775, 0.5434208245126285)
(0.8, 0.5236067977499789)
(0.825, 0.5029150066335188)
(0.85, 0.48114916731037083)
(0.875, 0.45802669529663687)
(0.9, 0.433113883008419)
(0.925, 0.40568063937629145)
(0.95, 0.3743033988749893)
(0.975, 0.33530694150420937)
(1.0, 0.25)
    };
    \addlegendentry{Single-site encoding}

\addplot[curve lower bound]
    coordinates {
    (0.0, 1.0)
(0.025, 0.9909926953947771)
(0.05, 0.9814441331752503)
(0.075, 0.9709628740973341)
(0.1, 0.9598698575698623)
(0.125, 0.9486907557052919)
(0.15, 0.9375622630637775)
(0.175, 0.9254038655583131)
(0.2, 0.9132666274547769)
(0.225, 0.8988892827384435)
(0.25, 0.8821553699138424)
(0.275, 0.867031490494568)
(0.3, 0.8519518728614471)
(0.325, 0.8383420821372491)
(0.35, 0.8226863858504019)
(0.375, 0.8077311140752307)
(0.4, 0.7945839445181985)
(0.425, 0.7810458535407402)
(0.45, 0.7652706028768054)
(0.475, 0.7491148862419751)
(0.5, 0.7331165186279065)
(0.525, 0.7202121003742319)
(0.55, 0.7010115319696172)
(0.575, 0.683494815110348)
(0.6, 0.667455703209831)
(0.625, 0.6528871226964006)
(0.65, 0.6351048171073845)
(0.675, 0.6175220582554932)
(0.7, 0.6033896219843025)
(0.725, 0.5852913275766957)
(0.75, 0.5661006739547093)
(0.775, 0.5463631141073323)
(0.8, 0.5249269434127574)
(0.825, 0.5082089279619834)
(0.85, 0.48146155025842324)
(0.875, 0.4581371740281108)
(0.9, 0.43440324850735346)
(0.925, 0.4056976109222984)
(0.95, 0.37430339887497166)
(0.975, 0.33530694150418916)
(1.0, 0.25000001126454874)
    };
\addlegendentry{Lower bound from Corollary~\ref{coro:SDP_rank}, $\left(\gamma_{\mathrm{comp}}(V)\right)^2$ at the best encoder found}

\end{axis}
\end{tikzpicture}
\caption{Entanglement fidelity with isometric encoders for three copies, i.e.\ $\A_{\eta}^{\otimes 3}$, as a function of the damping parameter $\eta$. Upper bounds: level~$2$ of the decoder hierarchy and of the hierarchy of~\cite{Berta.2022}. Lower bounds: single-site encoding and Corollary~\ref{coro:SDP_rank} at the best encoder found, which exceeds single-site encoding by at most about $0.016$. The gap between the best upper and lower bounds reaches about $0.05$.}\label{fig:three_copies_amplitude_damping}
\end{figure}

We then move on to applying our optimisation programs to independent and identically distributed copies of the amplitude damping channel.
With three copies, the program of Corollary~\ref{coro:SDP_rank} gives a lower bound that is slightly above the trivial encoding on a single site (see Figure~\ref{fig:three_copies_amplitude_damping}).
This is in contrast to the depolarising channel where we did not find any improvement relative to this naive single-site encoding for three copies.
For the lower bounds, we report only the results obtained using the decoupling formulation.

The upper bounds are considerably looser than in the depolarising channel case.
We plot the second level of both the decoder hierarchy, $U_2^{\mathrm{dec}}$, and the hierarchy of~\cite{Berta.2019, Berta.2022}.
Neither hierarchy consistently yields tighter bounds across the range of damping parameters considered.

\begin{figure}[!htbp]
    \centering
    \begin{tikzpicture}[scale=0.8]
    \begin{axis}[
    xmin=0,
    xmax=1,
    width=14cm,
    height=8cm,
    xlabel={Damping parameter $\eta$},
    ylabel={Entanglement fidelity},
    accessible legend,
    grid=major,
]

\addplot[curve decoder]
    coordinates {
    (0.0, 1.0)
    (0.05, 0.9976765496955458)
    (0.1, 0.9903369639211289)
    (0.15, 0.978963946977277)
    (0.2, 0.9638900729661921)
    (0.25, 0.945220964408651)
    (0.3, 0.9235411998182533)
    (0.35, 0.8992313291502925)
    (0.4, 0.8725191535054727)
    (0.45, 0.8438160917329857)
    (0.5, 0.8133530676739732)
    (0.55, 0.7812500576496297)
    (0.6, 0.7472318085565974)
    (0.65, 0.7117734687286097)
    (0.7, 0.6742779845987263)
    (0.75, 0.6346195187588703)
    (0.8, 0.5917637942358471)
    (0.85, 0.5442196911331227)
    (0.9, 0.48886991413348346)
    (0.95, 0.41779997348960307)
    (1.0, 0.2500001317530375)
    };
    \addlegendentry{Level $2$ of the decoder hierarchy, $U^{\mathrm{dec}}_2$}

    \addplot[curve decoupling]
    coordinates {
    (0.0, 1.0)
    (0.05, 0.9994994416285115)
    (0.1, 0.9980585559555826)
    (0.15, 0.9956559666835492)
    (0.2, 0.9921983747451858)
    (0.25, 0.9875628646318533)
    (0.3, 0.9816331689647071)
    (0.35, 0.9742630845222721)
    (0.4, 0.9652905441057895)
    (0.45, 0.95446436274705)
    (0.5, 0.9414163816319886)
    (0.55, 0.9257118480296401)
    (0.6, 0.9066952635319002)
    (0.65, 0.8834664679620998)
    (0.7, 0.8549710445430857)
    (0.75, 0.8197397683012628)
    (0.8, 0.7754409636721592)
    (0.85, 0.7183034119555908)
    (0.9, 0.6412615161994185)
    (0.95, 0.527914505439336)
    (1.0, 0.25015439718985494)
    };
    \addlegendentry{Level $1$ of the decoupling hierarchy, $\left(U^{\mathrm{comp}}_1\right)^2$}

    \addplot[curve berta]
    coordinates {
    (0.0, 1.0)
(0.05, 0.9999742247761161)
(0.1, 0.999781783003742)
(0.15, 0.9992216210582063)
(0.2, 0.9980523344090417)
(0.25, 0.9959891866871645)
(0.3, 0.9927002474579896)
(0.35, 0.9877976035208225)
(0.4, 0.9808313389822217)
(0.45, 0.9712794782655537)
(0.5, 0.9585446086425857)
(0.55, 0.9419479459757304)
(0.6, 0.9206861143316473)
(0.65, 0.8938030982954086)
(0.7, 0.8601398401536833)
(0.75, 0.8181879798012299)
(0.8, 0.7656712380122758)
(0.85, 0.6992297919297474)
(0.9, 0.614316092125349)
(0.95, 0.5005814982756667)
(1.0, 0.25000000002659106)
    };
    \addlegendentry{Level $1$ of the hierarchy of~\cite{Berta.2022}}

    \addplot[curve single site]
    coordinates {
    (0.0, 1.0)
(0.025, 0.9874604414532875)
(0.05, 0.974839717240448)
(0.075, 0.9621346015417835)
(0.1, 0.9493416490252569)
(0.125, 0.9364571733467425)
(0.15, 0.9234772228646444)
(0.175, 0.9103975531146237)
(0.2, 0.8972135954999578)
(0.225, 0.8839204215414752)
(0.25, 0.8705127018922193)
(0.275, 0.85698465914816)
(0.3, 0.8433300132670378)
(0.325, 0.8295419181288747)
(0.35, 0.8156128874149274)
(0.375, 0.8015347075210476)
(0.4, 0.7872983346207417)
(0.425, 0.7728937722025774)
(0.45, 0.7583099243547831)
(0.475, 0.7435344186547359)
(0.5, 0.7285533905932737)
(0.525, 0.7133512188022556)
(0.55, 0.6979101966249686)
(0.575, 0.6822101202601324)
(0.6, 0.6662277660168379)
(0.625, 0.6499362178478972)
(0.65, 0.6333039891549809)
(0.675, 0.6162938562747844)
(0.7, 0.598861278752583)
(0.725, 0.5809522120425378)
(0.75, 0.5625)
(0.775, 0.5434208245126285)
(0.8, 0.5236067977499789)
(0.825, 0.5029150066335188)
(0.85, 0.48114916731037083)
(0.875, 0.45802669529663687)
(0.9, 0.433113883008419)
(0.925, 0.40568063937629145)
(0.95, 0.3743033988749893)
(0.975, 0.33530694150420937)
(1.0, 0.25)
    };
    \addlegendentry{Single-site encoding}

    \addplot[curve lower bound]
    coordinates {
    (0.0, 1.0)
(0.025, 0.999220135303032)
(0.05, 0.9968916151489517)
(0.075, 0.9930102780329791)
(0.1, 0.987631860224283)
(0.125, 0.9806775349439838)
(0.15, 0.9723142418923575)
(0.175, 0.962353683607434)
(0.2, 0.9508197923924057)
(0.225, 0.9376618406639137)
(0.25, 0.9237408840772416)
(0.275, 0.907899592471735)
(0.3, 0.8906546155327364)
(0.325, 0.8720188152431794)
(0.35, 0.8522144038733458)
(0.375, 0.831191700897135)
(0.4, 0.8090807531887374)
(0.425, 0.7860366425213284)
(0.45, 0.762161834680358)
(0.475, 0.7463457546218732)
(0.5, 0.7315292762356354)
(0.525, 0.7185372018874221)
(0.55, 0.7002288826223562)
(0.575, 0.6854730822452515)
(0.6, 0.6677484296032464)
(0.625, 0.6512911062915375)
(0.65, 0.6366648081879467)
(0.675, 0.6175749947553911)
(0.7, 0.6017216495253795)
(0.725, 0.5828370087441934)
(0.75, 0.564645124347994)
(0.775, 0.5450782403386465)
(0.8, 0.5252388726002825)
(0.825, 0.503038724688928)
(0.85, 0.48182293033662366)
(0.875, 0.46175739340900107)
(0.9, 0.43356549913381337)
(0.925, 0.4056806393762803)
(0.95, 0.3743033988749737)
(0.975, 0.3353069415041909)
(1.0, 0.2500000118168642)
    };
    \addlegendentry{Lower bound from Corollary~\ref{coro:SDP_rank}, $\left(\gamma_{\mathrm{comp}}(V)\right)^2$ at the best encoder found}
    \end{axis}
    \end{tikzpicture}
    \caption{Entanglement fidelity with isometric encoders for four copies, i.e.\ $\A_{\eta}^{\otimes 4}$, as a function of the damping parameter $\eta$. Upper bounds: level~$2$ of the decoder hierarchy, the tightest for all $\eta$, and level~$1$ of the decoupling hierarchy and of the hierarchy of~\cite{Berta.2022}. Lower bounds: single-site encoding and Corollary~\ref{coro:SDP_rank} at the best encoder found, which exceeds single-site encoding by up to about $0.05$, around $\eta = 0.2$. The gap between the best upper and lower bounds reaches about $0.08$.}\label{fig:four_copies_amplitude_damping}
\end{figure}
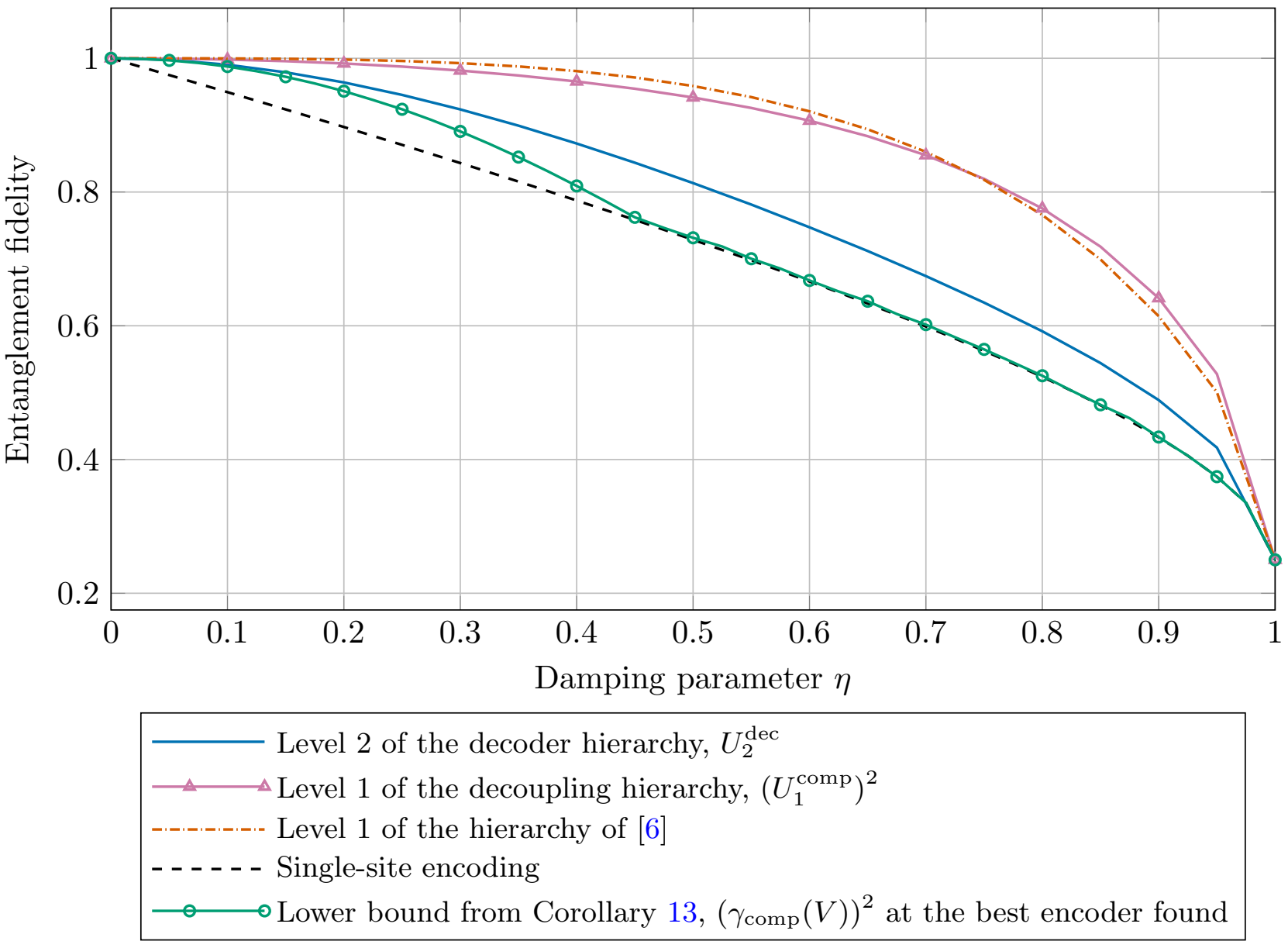

Finally, we plot in Figure~\ref{fig:four_copies_amplitude_damping} the numerical outcomes of our optimisation programs for four independent and identically distributed copies of the amplitude damping channel.
Note that it is the first number of copies for which an approximate quantum error-correcting code against the amplitude damping channel with a deterministic recovery is known~\cite{Leung.1997}.
The lower bounds given by the decoupling program of Corollary~\ref{coro:SDP_rank}, $\left(\gamma_{\mathrm{comp}}(V)\right)^2$ at the best encoder found, therefore show a lobe that significantly outperforms the single-site encoding. 
The lower bounds obtained using the decoder formulation are omitted, as they coincide numerically with those obtained using the decoupling formulation.

The upper bounds are even looser than for three copies.
The second level of the decoder hierarchy, $U_2^{\mathrm{dec}}$, is only numerically tight for small values of $\eta$, that is $\eta \leq 0.05$.
Furthermore, it is uniformly tighter than the first level of both the decoupling hierarchy, $\left(U_1^{\mathrm{comp}}\right)^2$, and the hierarchy of~\cite{Berta.2019, Berta.2022}. 
Note that neither of the latter is uniformly tighter than the other.

Lower bounds for $\D_p^{\otimes3}$, $\A_\eta^{\otimes3}$ and $\A_\eta^{\otimes4}$ were obtained from the decoupling formulation.  
Maximising $V\mapsto\gamma_{\mathrm{comp}}(V)$ was performed by Riemannian gradient ascent on the complex Stiefel manifold~\cite{Absil.2008,Edelman.1998}, with a polar retraction and a monotone backtracking line search based on the computed lower bounds on $\gamma_{\mathrm{comp}}$.
For each isometry $V$, we approximate $\gamma_{\mathrm{comp}}(V)$ from below by alternating maximisation over a unitary $U$ and $s=\sqrt{\sigma}$, with closed-form updates, exploiting the identity $F(\tau_{ER}(V),\sigma\otimes\tfrac{I}{2})=\tfrac{1}{\sqrt{2}}\max_U\mathrm{Re}\,\tr[U\sqrt{\tau_{ER}(V)}\,(s\otimes I_R)]$.
For fixed $s$, the optimal $U$ is $U^\star(s)=W^*$, where $W$ is the unitary factor of the polar decomposition
\begin{equation*}
    \sqrt{\tau_{ER}(V)}\,(s\otimes I_R) = W\,\bigl|\sqrt{\tau_{ER}(V)}\,(s\otimes I_R)\bigr|,
\end{equation*}
and for fixed $U$, the optimal $s$ is
\begin{equation*}
    s^\star(U)=\frac{H_+}{\lVert H_+\rVert_2},
    \qquad
    H=\tfrac12\bigl(T+T^*\bigr),
    \quad
    T=\tr_R\!\bigl(U\sqrt{\tau_{ER}(V)}\bigr),
\end{equation*}
where $H_+$ is the positive part of $H$.
The gradient follows from Danskin's theorem~\cite{Danskin.1966} and the variational form $F(\rho,\omega)=\tfrac12\inf_{Y>0}[\tr(Y\rho)+\tr(Y^{-1}\omega)]$, obtained by a Schur complement from the dual semidefinite program for the fidelity~\cite[Section~3.2.2]{Watrous.2018} used in the proof of Lemma~\ref{lemma:dual_complementary}.
For $\D_p^{\otimes5}$, the environment has dimension $4^5=1024$, which makes this scheme prohibitively slow, and we used instead the decoder formulation of eq.~\eqref{eq:primal_decoder} in Section~\ref{sec:stiefel_sdps}.
We alternate between a decoder update and an encoder update, both of which are monotone minorisation--maximisation steps with a closed-form solution.
By eq.~\eqref{eq:relation_gammas}, $\gamma_{\mathrm{dec}}(V)=\gamma_{\mathrm{comp}}(V)^2$ for every isometry $V$, so both schemes aim at maximising the same entanglement fidelity.
Every lower bound reported in the figures is attained by an explicit pair $(V,\sigma)$, or $(V,H)$ for $\D_p^{\otimes5}$, hence is valid.
Note also that none of the lower bounds presented in our figures required solving any semidefinite program.
The ascent is started from the single-site encoder, from known codes (the four-qubit code of~\cite{Leung.1997} for four and five copies, and the five-qubit code for five copies), and from $N$ random isometries, and we keep the best value. 
We take $N=20$ for $\D_p^{\otimes3}$, $N=40$ for $\A_\eta^{\otimes3}$ and $\A_\eta^{\otimes4}$, and $N=10$ for $\D_p^{\otimes5}$ (where we also restrict a first pass to encoders invariant under cyclic permutations of the qubits, then use the best encoders of neighbouring values of $p$ as starting points).
Upper bounds were computed by solving the semidefinite programs of the hierarchies, after symmetry reduction, with MOSEK, Clarabel, SCS and SDPA depending on the size.
Numerical experiments were run on a laptop with an Intel Core i7-13800H processor (14 cores, 20 threads) and 31 GB of RAM.

\appendix

\section{Computational model}\label{sec:computational_model}

In this section we formally present the computational model of Definition~\ref{def:computational_model} and we show that the reduction developed in Section~\ref{sec:NP-completeness} produces instances that are expressed in this model in polynomial time.
This completes the proof of Theorem~\ref{thm:NP_completeness_MaxEntFidelity} in Section~\ref{sec:exact_construction}.

We specialise the computational model of~\cite{contraction_coef}. 
A real number $\beta$ is \emph{algebraic} if $P(\beta) = 0$ for some non-zero polynomial $P \in \Z[X]$. 
We represent it by a pair $(P,I)$, where $P\in\Z[X]$ is a non-zero, square-free polynomial vanishing at $\beta$, i.e.\ $P$ has no repeated factor, so that all its roots are simple, and where $I$ is a rational interval containing $\beta$ and no other real root of $P$. The polynomial $P$ is given by the list of its integer coefficients, written in binary.
Note that it is not required to be the minimal polynomial of $\beta$.
We write $\Q(i) = \{a + ib \mid a,b\in\Q\}$ and, for a positive rational number $s$, $\Q(\sqrt{s}) = \{a + b\sqrt{s} \mid a,b\in\Q\}$ and $\Q(i,\sqrt{s}) = \{\alpha + \beta\sqrt{s} \mid \alpha,\beta\in\Q(i)\}$. 
These sets are fields, in which the arithmetic operations reduce to rational arithmetic on the coordinates $a,b$ or $\alpha,\beta$. 
In particular, if $\sqrt{s}$ is irrational, inverses are computed with $(\alpha + \beta\sqrt{s})^{-1} = (\alpha - \beta\sqrt{s})/(\alpha^2 - \beta^2s)$, where $\alpha^2 - \beta^2 s \neq 0$ for $(\alpha,\beta) \neq (0,0)$.

\begin{lemma}[Approximation of algebraic numbers]\label{lemma:approximation_algebraic}
    Let $\beta$ be a real algebraic number given by a pair $(P,I)$ of bit length $\ell$, with $P \in \Z[X]$ of degree at most $8$. 
    For all integers $p \geq 1$, a rational number $\widetilde{\beta}$ with $|\beta - \widetilde{\beta}| \leq 2^{-p}$ can be computed in time polynomial in $\ell + p$.
\end{lemma}

\begin{proof}
    Write $I = [l,u]$. If $P(l)P(u) = 0$, $\beta$ is an endpoint of $I$.
    Otherwise, $\beta$ is the only root of $P$ in $I$ and it is simple, so that $P(l)P(u) < 0$.
    We then bisect: we compute exactly the sign of $P$ at the midpoint of the current interval and keep the half on which $P$ changes sign.
    After $t$ bisections, the interval has length $(u-l)2^{-t}$.
    Since the endpoints of $I$ have bit length at most $\ell$, we have $\log_2(u-l)=O(\ell)$ whenever $u-l>1$. 
    Hence $O(\ell+p)$ bisections suffice to obtain an interval of length at most $2^{-p}$.
    Each step evaluates a polynomial of degree at most $8$ at a rational number of bit length $O(\ell + p)$.
\end{proof}

\begin{definition}[Bounded-degree model]\label{def:computational_model}
An instance is given by a tuple $(d_A,d_B,r,K_1,\dots,K_r)$, where $d_A\geq 2$, $d_B\geq 1$ and $r\geq 1$ are integers written in binary, and where the matrices $K_1,\dots,K_r \in \C^{d_B \times d_A}$ are given as \emph{dense} arrays. The real part and the imaginary part of each coefficient of these matrices are real algebraic numbers, each given by a pair $(P,I)$ as above, with $P$ of degree \emph{at most eight}. The size of an instance is the total bit length $L$ of this description.

Every instance is promised to be valid, i.e.\ each interval indeed contains exactly one real root of the corresponding polynomial, and to describe a channel, i.e.\ $\sum_{i=1}^r K_i^*K_i = I_{d_A}$.
\end{definition}

In the decision problem of Theorem~\ref{thm:NP_completeness_MaxEntFidelity}, we add the promise that $\N$ satisfies one of the two conditions of eq.~\eqref{eq:NP_hardness_gap}, and no requirement is made on inputs that violate the promises.
The condition $\sum_iK_i^*K_i = I_{d_A}$ is a promise, and not a condition that the verifier has to check: checking it exactly would require computing in the field generated by all the coefficients, whose degree may be exponential although each coefficient has degree at most $8$ (e.g.\ the square roots of $k$ distinct primes generate a field of degree $2^k$). 
None of our algorithms needs such a field: all computations are performed either on rational approximations, by Lemma~\ref{lemma:approximation_algebraic}, or coefficient by coefficient.

\subsection{Exact construction of the instances of the reduction}\label{sec:exact_construction}

We now show that the reduction presented in Section~\ref{sec:NP-completeness} produces instances of Definition~\ref{def:computational_model} in polynomial time, and not only channels that admit a short description. 
This result completes the proof of Theorem~\ref{thm:NP_completeness_MaxEntFidelity}.
We use standard results of computer algebra~\cite{vonzurGathen.2013}: Gaussian elimination over $\Q$ runs in polynomial time and produces numbers of polynomial bit length, and, for a $t\times t$ matrix whose entries are integers of absolute value at most $2^{b}$, Hadamard's inequality bounds the absolute value of its determinant by $t^{t/2}2^{tb}$, so that it has bit length $O(t(b+\log t))$.

\begin{proposition}\label{prop:poly_construction}
    Let $G$ be an instance of Graph 2-CSP as in~\cite[Theorem~3]{LeGall.2012} and let $n = |\Sigma|\cdot|V|$. Then a Hermitian orthonormal basis $H_1,\dots,H_m$ of $\widetilde{\S}^\perp$ and operators $R_a$ as in Definition~\ref{def:instances_reduction} can be chosen so that the Kraus operators $K_a = \ket{a}\otimes R_a$ of $\N_G$ are computed, in the model of Definition~\ref{def:computational_model}, by a deterministic algorithm running in time polynomial in $n$.
    The resulting instance has $d_A = 2n$, $d_B = 4mn \leq 16n^3$ and $r = 2m \leq 8n^2$, and the real and imaginary parts of its coefficients are algebraic numbers of degree at most $4$.
\end{proposition}

\begin{proof}
    \emph{Rational basis of $\widetilde{\S}^{\perp}$.}
    As explained in Section~\ref{sec:NP-completeness}, a basis $(\sigma_1,\ldots,\sigma_q)$ of $\S$ consisting of rational matrices can be computed in polynomial time.
    Set
    \begin{equation*}
        T=\S^\perp\cap(\S^*)^\perp.
    \end{equation*}
    Since the $\sigma_i$ are real, their adjoints are their transposes.
    Consequently, $\S^\perp$ is defined by the rational linear equations $\tr(\sigma_i^T w)=0$, while $T$ is defined by these equations together with $\tr(\sigma_i h)=0$, for $i=1,\ldots,q$.
    Gaussian elimination over $\Q$ yields rational bases $(w_a)_a$ of $\S^\perp$ and $(h_b)_b$ of $T$.
    By eq.~\eqref{eq:ortho_complement}, the elements of $\widetilde{\S}^\perp$ take the form
    \begin{equation}
    \begin{pmatrix}
        x&w\\z^*&y
    \end{pmatrix},
    \end{equation}
    with $w,z \in \S^\perp$ and $x-y \in T$.
    Hence, $x = y + t$ with $t \in T$ and $y$ arbitrary. 
    Therefore, a Hermitian basis of $\widetilde{\S}^{\perp}$ with coefficients in $\Q(i)$ is obtained from the union of the three families
    \begin{align*}
      \mathcal{M}_1 &= \left\{\begin{pmatrix} S_{kk'}&0\\0&S_{kk'}\end{pmatrix}\right\}_{k\geq k'}
            \cup\left\{ i\begin{pmatrix}D_{kk'}&0\\0&D_{kk'}\end{pmatrix}\right\}_{k>k'},\\
      \mathcal{M}_2 &= \left\{\begin{pmatrix}h_b+h_b^T&0\\0&0\end{pmatrix},\
            i\begin{pmatrix}h_b-h_b^T&0\\0&0\end{pmatrix}\right\}_b,\\
      \mathcal{M}_3 &= \left\{\begin{pmatrix}0&w_a\\w_a^T&0\end{pmatrix},\
            i\begin{pmatrix}0&w_a\\-w_a^T&0\end{pmatrix}\right\}_a,
    \end{align*}
    where $S_{kk'} = E_{kk'} + E_{k'k}$, $D_{kk'} = E_{kk'} - E_{k'k}$ and $(E_{kk'})_{k,k'}$ are the standard matrix units, i.e.\ $E_{kk'} = \ketbra{k}{k'}$.
    The families $\mathcal{M}_1$ and $\mathcal{M}_3$ are linearly independent over $\R$, and, because of their block structures, the sum of the real spans of $\mathcal{M}_1$, $\mathcal{M}_2$ and $\mathcal{M}_3$ is direct.
    Hence, it suffices to order the elements of $\mathcal{M}_2$ arbitrarily and to discard, by Gaussian elimination over $\Q$ on the real and imaginary parts of their coefficients, each element of $\mathcal{M}_2$ that is a linear combination over $\R$ of the elements of $\mathcal{M}_2$ preceding it in this order (for instance $h_b-h_b^T=0$ when $h_b$ is symmetric).
    All these matrices have polynomial bit length.

    \emph{Orthogonalisation.}
    For Hermitian operators $x,y$ with coefficients in $\Q(i)$, the Hilbert--Schmidt product $\langle x|y \rangle = \tr(xy)$ is real and belongs to $\Q(i)$, hence it is rational. 
    Let $G_1^{(0)},\dots,G_m^{(0)}$ be the elements of the basis above, in an arbitrary order.
    We first apply the Gram--Schmidt procedure without normalising the intermediate vectors:
    \begin{equation}
        G_j = G_j^{(0)}
        - \sum_{\ell<j}
          \frac{\tr(G_\ell G_j^{(0)})}{\tr(G_\ell^2)}G_\ell,
        \qquad
        s_j=\tr(G_j^2).
    \end{equation}
    We then normalise the resulting orthogonal basis by setting, for all $j$,
    \begin{equation}
        H_j=\frac{G_j}{\sqrt{s_j}}.
    \end{equation}
    By induction, the operators $G_j$ are Hermitian, with coefficients in $\Q(i)$, pairwise orthogonal, and non-zero by linear independence of the $G_j^{(0)}$. Thus $s_j$ is a positive rational number.
    The coefficients of $G_j$ also have polynomial bit length.
    Indeed, $G_j$ is obtained by subtracting from $G_j^{(0)}$ its orthogonal projection onto $\operatorname{span}\{G_1^{(0)},\ldots,G_{j-1}^{(0)}\}$.
    The coefficients of this projection solve a rational linear system whose dimension and input bit length are polynomial.
    By Cramer's rule and Hadamard's bound, its solution has polynomial bit length. The same then holds for $G_j$ and $s_j=\tr(G_j^2)$.
    The operators $H_1,\dots,H_m$ are Hermitian, orthonormal, and they form a basis of $\widetilde{\S}^\perp$ over $\C$ by the previous paragraph. 
    The coefficients of $H_j$ belong to $\Q(i,\sqrt{s_j})$, and $\|H_j\|_{\mathrm{op}} \leq \|H_j\|_2 = 1$.

    \emph{Factorisation of the effects.}
    Fix $j$ and a sign, and write
    \begin{equation*}
        F=F_{j,\pm} =\frac{1}{2m}\left(I_{2n}\pm\frac{H_j}{2}\right).
    \end{equation*}
    The entries of $F$ belong to $\Q(i,\sqrt{s_j})$ and have polynomial bit length.
    Moreover, $F \geq I_{2n}/(4m)>0$. 
    We compute an $LDL^*$ factorisation
    \begin{equation*}
        F=\Lambda D\Lambda^*,\qquad D=\operatorname{diag}(d_1,\ldots,d_{2n})>0,
    \end{equation*}
    by exact elimination over $\Q(i,\sqrt{s_j})$, and set $R_{j,\pm}=D^{1/2}\Lambda^*$.
    Thus $R_{j,\pm}^*R_{j,\pm}=F$.
    
    All pivots are non-zero because $F$ is positive definite. 
    The factorisation uses polynomially many arithmetic operations in the fixed-degree field $\Q(i,\sqrt{s_j})$. 
    Its entries have polynomial bit length: indeed, the coefficients computed by elimination are ratios of minors of $F$, whose bit lengths are polynomial by Hadamard's bound. 
    Since $F$ is Hermitian, each pivot $d_t$ is a positive real element of $\Q(i,\sqrt{s_j})$, hence belongs to $\Q(\sqrt{s_j})$.
    
    Each entry of $R_{j,\pm}=D^{1/2}\Lambda^*$ is of the form $\sqrt{d_t}\,\overline{\Lambda_{u,t}}$. 
    Since $d_t$ is real and belongs to $\Q(i,\sqrt{s_j})$, its imaginary part vanishes and we can write $d_t=a+b\sqrt{s_j}>0$ with $a,b\in\Q$.
    Moreover,
    \begin{equation*}
    \overline{\Lambda_{u,t}}
    =(c_1+c_2\sqrt{s_j})+i(c_3+c_4\sqrt{s_j}),
    \qquad c_1,c_2,c_3,c_4\in\Q.
    \end{equation*}
    Thus the real and imaginary parts of every entry of $R_{j,\pm}$ are each of the form
    \begin{equation*}
    \beta=(c+c'\sqrt{s_j})\sqrt{a+b\sqrt{s_j}},
    \qquad a,b,c,c'\in\Q,
    \end{equation*}
    with rational parameters of polynomial bit length.
    Hence, there are $e,f \in \Q$ such that
    \begin{equation*}
    \beta^2 = e + f\sqrt{s_j}.
    \end{equation*}
    Then, $(\beta^2 - e)^2 - f^2s_j = 0$, which gives a non-zero polynomial
    \begin{equation*}
        (X^2-e)^2-f^2s_j\in\Q[X],
        \qquad e,f\in\Q,
    \end{equation*}
    that vanishes at $\beta$.
    After clearing denominators and taking the square-free part, this gives an integer polynomial of degree at most four and polynomial bit length.
    Standard fixed-degree real-root isolation, based on Mahler's root-separation bound~\cite{Mahler.1964} and using the displayed expression to select the intended root, computes a rational isolating interval in polynomial time. 
    Hence every coefficient of $R_{j,\pm}$ has the representation required by Definition~\ref{def:computational_model}.
    
    \emph{Conclusion.}
    The Kraus operators $K_a = \ket{a}\otimes R_a$, $a \in [m]\times\{+,-\}$, only add zero coefficients.
    Note that the coefficients are encoded one by one: the square roots of the different $s_j$ and $d_t$ are never gathered in a common field. 
    The resulting instance has $d_A = 2n$, $d_B = 2m\cdot 2n \leq 16n^3$ and $r = 2m \leq 8n^2$, so that the number of coefficients is polynomial in $n$, and each of them is computed in polynomial time by the previous steps. 
    The instance satisfies the validity promise of Definition~\ref{def:computational_model} by construction, and $\sum_aK_a^*K_a = \sum_aF_a = I_{2n}$, as shown after Definition~\ref{def:instances_reduction}.
\end{proof}

\section{Membership in \NP}\label{sec:NP_membership}

In this section, we show that the decision problem of Theorem~\ref{thm:NP_completeness_MaxEntFidelity} is actually in \NP~when its instances are expressed in the computational model of Definition~\ref{def:computational_model}.
Together with Theorem~\ref{thm:NP_completeness_MaxEntFidelity}, this proves Proposition~\ref{thm:NP_membership}.
Given a YES instance $\N$ for the promise problem of Theorem~\ref{thm:NP_completeness_MaxEntFidelity}, we construct certificates and a verifier that accepts $\N$ in polynomial time.
The natural certificate is an optimal pair of encoder and decoder. 
However, their coefficients cannot, in general, be written exactly with polynomially many bits.
Our verifier therefore only receives rational approximations of an encoder and of a decoder, and it only evaluates the entanglement fidelity approximately. 
The gap of the promise absorbs the resulting errors.

Throughout this section, we fix an instance $\N$ represented as $(d_A,d_B,r,K_1,\dots,K_r)$ as in Definition~\ref{def:computational_model}, and we denote by $L$ the bit length of its description. We write $g = \kappa/d_A^3$ for the gap of the promise in eq.~\eqref{eq:NP_hardness_gap}, so that either $\max_{\D,\E}F_e(\D\N\E) = 1$ or $\max_{\D,\E}F_e(\D\N\E) \leq 1-g$. Since $\kappa \leq 1$ and $d_A\geq 2$, we have $0 < g \leq 1$, and $\log(1/g) = O(\log d_A)$.

The verifier only deals with isometric encoders. This is sufficient, regardless of whether the maximisation in eq.~\eqref{eq:NP_hardness_gap} is over general or isometric encoders. Indeed, if $F_e(\D\N\E) = 1$ for a general encoder $\E$, then, by~\cite[Proposition~5.1]{Kretschmann.2004}, there is an isometric encoder $\E_V$ with $F_e(\D\N\E_V) \geq F_e(\D\N\E)^2 = 1$. Conversely, if the optimum over general encoders is at most $1-g$, so is the optimum over isometric encoders.

We write $N : \C^{d_A} \to \C^{d_B}\otimes\C^{r}$ for the Stinespring isometry of $\N$ associated with its Kraus operators, that is, $N = \sum_{j=1}^r K_j\otimes\ket{j}$. 

\paragraph{Form of the certificate.}
An isometric encoder is described by an isometry $V \in \C^{d_A\times 2}$.
A decoder $\D : \cL(\C^{d_B}) \to \cL(\C^2)$ has a Choi matrix of rank at most $2d_B$, so that it admits an operator-sum decomposition with at most $2d_B$ Kraus operators. Completing with zero operators, we can assume that these Kraus operators are exactly $D_1,\dots,D_{2d_B} \in \C^{2\times d_B}$. The decoder is then described by its Stinespring isometry $W : \C^{d_B} \to \C^2\otimes\C^{2d_B}$, $Wx = \sum_{\ell}D_\ell x\otimes\ket{\ell}$, which is a $4d_B\times d_B$ matrix.
A certificate is a pair of matrices
\begin{equation}
    X \in \Q(i)^{d_A\times 2}, \qquad Y \in \Q(i)^{4d_B\times d_B},
\end{equation}
where $Y$ admits a block decomposition akin to that of $W$: for $x \in \C^{d_B}$, $Yx = \sum_{\ell=1}^{2d_B}Y_\ell x \otimes\ket{\ell}$ with $Y_\ell \in \Q(i)^{2\times d_B}$.
 The real and imaginary parts of all coefficients of $X$ and $Y$ are of the form $k/2^q$, with $k$ an integer and $q = \lceil \log_2(4M/\tau)\rceil$, where $M = 2d_A + 4d_B^2$ is the total number of coefficients of $V$ and $W$ and where we let 
 \begin{equation}
     \tau = \frac{g}{100}.
 \end{equation}
 Moreover, we impose $|k| \leq 2^{q}$, so that the real and imaginary parts of the coefficients of $X$, $Y$ are in $[-1,1]$.
Such a certificate has bit length $O(M\log(M/g))$.
Since $d_A, d_B \leq L$ and $\log(1/g) = O(\log L)$, this is polynomial in $L$.

For any such pair $(X,Y)$, we define the polynomial function
\begin{equation}\label{eq:objective_certificate}
    f(X,Y) = \frac{1}{4}\sum_{j=1}^{r}\sum_{\ell=1}^{2d_B}\left|\tr(Y_\ell K_j X)\right|^2 .
\end{equation}
If $X$ and $Y$ are isometries, the maps $\E_X : x\mapsto XxX^*$ and $\D_Y : x \mapsto \sum_\ell Y_\ell x Y_\ell^*$ are respectively an isometric encoder and a decoder with Kraus operators $(Y_\ell)_\ell$. 
The channel $\D_Y\N\E_X$ then has Kraus operators $(Y_\ell K_j X)_{\ell,j}$, so that $f(X,Y) = F_e(\D_Y\N\E_X)$ (see~\cite{Nielsen.2010}). 
Note, however, that $f(X,Y)$ is defined even if $X$ and $Y$ are not isometries.

\paragraph{Verification algorithm.}
Given a certificate $(X,Y)$, the verifier performs the following steps.
\begin{enumerate}
    \item It checks the format of $X$ and $Y$ and computes exactly the rational numbers $\|X^*X - I_2\|_2^2$ and $\|Y^*Y - I_{d_B}\|_2^2$. It rejects if one of them is larger than $\tau^2$.
    \item It computes matrices $\widetilde{K}_1,\dots,\widetilde{K}_r$ with coefficients in $\Q(i)$, such that the operator $\widetilde{N} = \sum_{j\in[r]}\widetilde{K}_j\otimes \ket{j}$ satisfies
    \begin{equation}\label{eq:noise_approximation}
        \|\widetilde{N} - N\|_2 \leq \frac{g}{1000}.
    \end{equation}
    To do so, it suffices to approximate the real and imaginary parts of the $r d_Ad_B$ coefficients of the $K_j$ up to an absolute error $\varepsilon$ with $\varepsilon\sqrt{2rd_Ad_B} \leq g/1000$. This requires $O(\log(rd_Ad_B/g))$ bits of precision, and can be done in time polynomial in $L$ by Lemma~\ref{lemma:approximation_algebraic}.
    \item It computes exactly the rational number $\widehat{f}(X,Y)$ obtained by replacing $K_j$ by $\widetilde{K}_j$ in eq.~\eqref{eq:objective_certificate}, and accepts if and only if
    \begin{equation}\label{eq:threshold}
        \widehat{f}(X,Y) \geq 1 - \frac{g}{2}.
    \end{equation}
\end{enumerate}
All these steps are deterministic and are performed in time polynomial in $L$, since they only involve exact arithmetic on polynomially many rational numbers of polynomial bit length.
The verifier never checks that $X$ and $Y$ are exact isometries, nor does it compute the exact value of the entanglement fidelity. The following lemma controls the errors that result from these approximations.

\begin{lemma}[Stability of the objective]\label{lemma:stability_objective}
    Let $(X,Y)$ be a certificate that passes step 1 of the verifier.
    Then
    \begin{equation}
        \|X\|_{\mathrm{op}} \leq \sqrt{1+\tau}, \quad \|Y\|_{\mathrm{op}} \leq \sqrt{1+\tau}.
    \end{equation}
    Furthermore,
    \begin{equation}
        X_0 = X(X^*X)^{-1/2}, \qquad Y_0 = Y(Y^*Y)^{-1/2}
    \end{equation}
    are well-defined isometries such that
    \begin{equation}\label{eq:evaluation_error}
    \|X-X_0\|_{\mathrm{op}} \leq \tau,\quad \|Y-Y_0\|_{\mathrm{op}} \leq \tau, \quad \bigl|\widehat f(X,Y)-f(X_0,Y_0)\bigr|< 9\tau.
    \end{equation}
    In particular, $f(X_0,Y_0) = F_e(\D_{Y_0}\N\E_{X_0})$, where $\D_{Y_0}$ is a decoding channel and $\E_{X_0}$ an isometric encoding channel.
\end{lemma}

\begin{proof}
    Since $X$ passes step 1, $\|X^*X - I_2\|_{\mathrm{op}} \leq \|X^*X - I_2\|_2 \leq \tau$, so that the eigenvalues of $X^*X$ lie in $[1-\tau, 1+\tau]$, hence $\|X\|_{\mathrm{op}} \leq \sqrt{1+\tau}$. 
    In particular, $X^*X$ is invertible, as $\tau < 1$.
    Then $X_0^*X_0 = (X^*X)^{-1/2}X^*X(X^*X)^{-1/2} = I_2$, so that $X_0$ is an isometry.
    Furthermore, $X = X_0(X^*X)^{1/2}$, so that
    \begin{equation}
        \|X - X_0\|_{\mathrm{op}} = \|X_0((X^*X)^{1/2} - I_2)\|_{\mathrm{op}} \leq \max_{\lambda \in [1-\tau,1+\tau]}|\sqrt{\lambda} - 1| = \max_{\lambda \in [1-\tau,1+\tau]}\frac{|\lambda - 1|}{\sqrt{\lambda}+1} \leq \tau.
    \end{equation}
    The same argument applies to $Y$, which proves that $\|Y-Y_0\|_{\mathrm{op}} \leq \tau$ and $\|Y\|_{\mathrm{op}} \leq \sqrt{1+\tau}$.
    Note that $X_0$ and $Y_0$ are only used in the analysis: the verifier does not compute them.

    We now compare $\widehat f(X,Y)$ with $f(X_0,Y_0)$.
    We write
    \begin{equation}
        a_{\ell j}=\frac12\tr(Y_\ell\widetilde K_jX),
        \qquad
        b_{\ell j}=\frac12\tr((Y_0)_\ell K_jX_0),
    \end{equation}
    and let $a=(a_{\ell j})_{\ell,j}$ and $b=(b_{\ell j})_{\ell,j}$ be the vectors collecting these traces.
    Then $\widehat f(X,Y)=\sum_{\ell,j}|a_{\ell j}|^2 = \|a\|_{\ell_2}^2$ and $f(X_0,Y_0)=\sum_{\ell,j}|b_{\ell j}|^2 = \|b\|_{\ell_2}^2$.
    Thus,
    \begin{align}
    |\widehat f(X,Y)-f(X_0,Y_0)| &= |\|a\|_{\ell_2}^2 - \|b\|_{\ell_2}^2| \\
    &= |\|a\|_{\ell_2} - \|b\|_{\ell_2}|(\|a\|_{\ell_2} + \|b\|_{\ell_2})\\
    &\leq \|a-b\|_{\ell_2} (\|a\|_{\ell_2} + \|b\|_{\ell_2}),
    \end{align}
    where we used the reverse triangle inequality.
    Finally, $|\tr(T)|^2\leq2\|T\|_2^2$ for every $T\in\cL(\C^2)$, and $\|Z\|_2^2\leq2\|Z\|_{\mathrm{op}}^2$ for every matrix $Z$ with rank at most $2$. 
    Summing the first inequality over the blocks $(\ell,j)$ and applying the second one to $Z=(Y\otimes I_r)\widetilde{N}X$, which has two columns and hence rank at most $2$, yields
    \begin{equation}
        \|a\|_{\ell_2}^2 = \frac{1}{4}\sum_{j,\ell}|\tr(Y_{\ell}\widetilde{K}_jX)|^2 \leq \frac{1}{2}\sum_{j,\ell}\|Y_{\ell} \widetilde{K}_jX\|_2^2 = \frac{1}{2}\|(Y\otimes I_r)\widetilde{N}X\|_2^2 \leq \|(Y\otimes I_r)\widetilde{N}X\|_{\mathrm{op}}^2.
    \end{equation}
    The same line of argument gives
    \begin{align}
    \|a-b\|_{\ell_2}
    &\leq \|(Y\otimes I_r)\widetilde N X
     -(Y_0\otimes I_r)NX_0\|_{\mathrm{op}},\\
    \|b\|_{\ell_2}
    &\leq\|(Y_0\otimes I_r)NX_0\|_{\mathrm{op}}.
    \end{align}
    By the sub-multiplicativity of the operator norm and the triangle inequality,
    \begin{align*}
    &\|(Y\otimes I_r)\widetilde N X
      -(Y_0\otimes I_r)N X_0\|_{\mathrm{op}}\\
    &\quad= \|(Y \otimes I_r)(\widetilde{N}-N)X + ((Y-Y_0)\otimes I_r)NX + (Y_0\otimes I_r)N(X-X_0)\|_{\mathrm{op}}\\
    &\quad\leq
    \|Y\|_{\mathrm{op}}\|\widetilde N-N\|_{\mathrm{op}}
        \|X\|_{\mathrm{op}}
    +\|Y-Y_0\|_{\mathrm{op}}\|X\|_{\mathrm{op}}
    +\|X-X_0\|_{\mathrm{op}}\\
    &\quad\leq
    (1+\tau)\frac{g}{1000}
    +\tau\sqrt{1+\tau}+\tau\\
    &\quad \leq 4\tau,
    \end{align*}
    where we used $\|\widetilde{N}-N\|_{\mathrm{op}} \leq \|\widetilde{N} - N\|_2 \leq g/1000 = \tau/10$. 
    Hence $\|a-b\|_{\ell_2} \leq 4\tau$.
    Since $N$, $X_0$ and $Y_0$ are isometries, $\|b\|_{\ell_2} \leq \|(Y_0\otimes I_r)N X_0\|_{\mathrm{op}}=1$, and also the triangle inequality yields 
    \begin{equation}
    \|a\|_{\ell_2} \leq \|(Y\otimes I_r)\widetilde N X\|_{\mathrm{op}} \leq \|(Y_0\otimes I_r)N X_0\|_{\mathrm{op}} + \|(Y\otimes I_r)\widetilde N X
      -(Y_0\otimes I_r)N X_0\|_{\mathrm{op}} \leq1+4\tau.
    \end{equation}
    Therefore
    \begin{equation*}
    |\widehat f(X,Y)-f(X_0,Y_0)|
    \leq(2+4\tau)\,4\tau<9\tau,
    \end{equation*}
    since $g \leq 1$ so that $\tau\leq1/100$.
\end{proof}

\begin{proposition}[Completeness and soundness of the verifier]\label{prop:verifier}\leavevmode
    \begin{enumerate}
        \item If $\max_{\D,\E}F_e(\D\N\E) = 1$, there is a certificate that the verifier accepts.
        \item If $\max_{\D,\E}F_e(\D\N\E) \leq 1 - g$, the verifier rejects every certificate.
    \end{enumerate}
\end{proposition}

\begin{proof}
\emph{Completeness.}
    Suppose that $\max_{\D,\E}F_e(\D\N\E)=1$.
    As explained above, there are an isometric encoder $\E_V$ and a decoder $\D$ with $f(V,W)=1$, where $W$ is a Stinespring isometry of $\D$ with $2d_B$ Kraus operators. 
    Round the real and imaginary parts of the entries of $V$ and $W$ to the nearest multiples of $2^{-q}$, obtaining $X$ and $Y$.
    This rounding is used only to establish the existence of a certificate and does not need to be computed during the verification procedure.
    Since there are at most $M$ entries in total,
    \begin{equation}\label{eq:rounding_bounds}
        \|X-V\|_2
        \leq \sqrt M\,2^{-q}\leq\frac{\tau}{4}.
    \end{equation}
    The same argument on $Y$ and $W$ yields $\|Y-W\|_2 \leq \tau/4$.
    As $V^*V=I_2$, we have
    \begin{align}
        \|X^*X-I_2\|_2
        &= \|X^*(X-V) + (X-V)^*V\|_2\\
        &\leq (\|X\|_{\mathrm{op}} + \|V\|_{\mathrm{op}})\|X-V\|_2\\
        &\leq (2\|V\|_{\mathrm{op}} + \|X-V\|_2)\|X-V\|_2\\
        &\leq (2 + \frac{\tau}{4})\frac{\tau}{4} \\
        &<\tau,
    \end{align}
    where we used the Hölder inequalities $\|AB\|_2 \leq \|A\|_{\mathrm{op}}\|B\|_2$ and $\|AB\|_2 \leq \|A\|_2\|B\|_{\mathrm{op}}$ for the first inequality and that $\|X\|_{\mathrm{op}} \leq \|V\|_{\mathrm{op}} + \|X-V\|_{\mathrm{op}} \leq \|V\|_{\mathrm{op}} + \|X-V\|_2$ by the triangle inequality and by the upper bound $\|x\|_{\mathrm{op}} \leq \|x\|_2$ true for all operators $x$.
    The same estimate holds for $\|Y^*Y-I_{d_B}\|_2 < \tau$ since $W^*W=I_{d_B}$ and $\|Y\|_{\mathrm{op}} \leq \|W\|_{\mathrm{op}} + \|Y-W\|_2 \leq 1 + \tau/4$.
    Thus $(X,Y)$ passes step 1.

    We define the entanglement-fidelity projector $P= \proj{\Phi} \otimes I_{2d_Br}$, with $\proj{\Phi}$ the maximally entangled state on the logical output and the reference, and $I_{2d_Br}$ the identity on the environments $\C^{2d_B}\otimes\C^{r}$ of the decoder and the noise.
    Since $f(V,W)= F_e(\D\N\E_V)=1$, we have
    \begin{equation}
    (I-P)\bigl[((W\otimes I_r)NV)\otimes I_R\bigr] \ket{\Phi}=0.
    \end{equation}
    Therefore,
    \begin{align}
    1-f(X_0,Y_0) &=\left\|(I-P)\bigl[((Y_0\otimes I_r)NX_0)\otimes I_R\bigr]\ket{\Phi}\right\|_{\ell_2}^2\\
    &\leq\left\|(Y_0\otimes I_r)NX_0-(W\otimes I_r)NV\right\|_{\mathrm{op}}^2\\
    &\leq\bigl(\|Y_0-W\|_{\mathrm{op}}+\|X_0-V\|_{\mathrm{op}}\bigr)^2\\
    &\leq \frac{25\tau^2}{4},
    \end{align}
    since $\|X_0-V\|_{\mathrm{op}} \leq \|X_0-X\|_{\mathrm{op}} + \|X-V\|_2 \leq \tau + \tau/4$ by Lemma~\ref{lemma:stability_objective} and eq.~\eqref{eq:rounding_bounds}, and similarly $\|Y_0-W\|_{\mathrm{op}} \leq 5\tau/4$.
    Together with $|\widehat f(X,Y)-f(X_0,Y_0)|<9\tau$, this gives
    \begin{equation}
        \widehat f(X,Y)
        >1-9\tau-\frac{25}{4}\tau^2
        >1-10\tau
        >1-\frac g2,
    \end{equation}
    where we used $\tau=g/100\leq1/100$.
    Hence the verifier accepts $(X,Y)$.
    
    \emph{Soundness.} Suppose that $\max_{\D,\E}F_e(\D\N\E) \leq 1 - g$ and let $(X,Y)$ be a certificate. If it does not pass step 1, it is rejected. Otherwise, let $X_0$ and $Y_0$ be the isometries of Lemma~\ref{lemma:stability_objective}. Then $\E_{X_0}$ is an isometric encoder and $\D_{Y_0}$ is a decoder, since $\sum_\ell (Y_0)_\ell^*(Y_0)_\ell = Y_0^*Y_0 = I_{d_B}$. Therefore, $f(X_0,Y_0) = F_e(\D_{Y_0}\N\E_{X_0}) \leq 1-g$. By eq.~\eqref{eq:evaluation_error} and the triangle inequality,
    \begin{equation}
        \widehat{f}(X,Y) \leq f(X_0,Y_0) + 9\tau \leq 1-g + \frac{9g}{100} < 1 - \frac{g}{2},
    \end{equation}
    and the verifier rejects $(X,Y)$.
\end{proof}

\begin{proof}[Proof of Proposition~\ref{thm:NP_membership}]
    The verifier above runs in time polynomial in $L$ on certificates of length polynomial in $L$. By Proposition~\ref{prop:verifier}, it accepts at least one certificate on every instance satisfying the first condition of eq.~\eqref{eq:NP_hardness_gap}, and rejects all certificates on every instance satisfying the second one. Hence, the promise problem of eq.~\eqref{eq:NP_hardness_gap} belongs to \NP.

    Together with Theorem~\ref{thm:NP_completeness_MaxEntFidelity}, this establishes the \NP-completeness of the promise problem.
\end{proof}

\section*{Acknowledgements}

This article supersedes a short version~\cite{self.short} presented at IEEE ISIT 2026 in which AI models (Google's Gemini) were only marginally used to improve the English and help with the formatting.
This longer version has been substantially reviewed and extended using OpenAI and Anthropic models, namely ChatGPT from version 5.6 to 6.3, Claude Sonnet and Opus, in versions 5 and 5.5.
Also, all the scripts that we ran to produce the plots in Section~\ref{sec:numerics} were produced by Anthropic's models.
ChatGPT 5.6 Sol and Astra were used to derive the hierarchies of Section~\ref{sec:bounds}.
ChatGPT Astra 6 also provided the verifier in Appendix~\ref{sec:NP_membership} and helped with improving Theorem~1 of the short version~\cite{self.short} by deriving the gap $\Omega(1/d_A^3)$ in Theorem~\ref{thm:NP_completeness_MaxEntFidelity}.
We used ChatGPT 6.2, 6.3 and Opus 5.5 to review this article.
We finally acknowledge the use of Anthropic's Claude Opus 5.5 to assist in selecting accessible colour palettes and markers for figures to improve accessibility for colour-blind readers.
The authors have checked all AI proofs and assume responsibility for the correctness of the mathematical arguments presented here.

This work is funded by the European Research Council (ERC Grant AlgoQIP, Agreement No.~851716).

\bibliographystyle{plainurl}
    \bibliography{bibliography}

\end{document}